\documentclass[submission,copyright,creativecommons]{eptcs}
\providecommand{\event}{TheDu'26 Postproceedings} % Name of the event you are submitting to

\usepackage[T1]{fontenc}
\usepackage{inputenc}

\usepackage{iftex}
\usepackage{tabularx}

\ifpdf
  \usepackage{underscore}         % Only needed if you use pdflatex.
  \usepackage[T1]{fontenc}        % Recommended with pdflatex
\else
  \usepackage{breakurl}           % Not needed if you use pdflatex only.
\fi

\usepackage{preamble/isabelle}
\usepackage{preamble/isabellesym}
\usepackage{preamble/isabelletags}

\usepackage{changepage}
\newcommand{\SNIPTEXT}[1]{} % remove #1 to ignore text commands
\newcommand{\SNIP}[2]{\expandafter\def\csname snippet--#1\endcsname{#2}}

\SNIP{axiomatization:where-0}{%
\setisabellecontext{Scratch}%
}%
\SNIP{axiomatization:where-1}{%
\ \ bool{\isacharunderscore}{\kern0pt}cases{\isacharcolon}{\kern0pt}\ {\isachardoublequoteopen}{\isasymforall}t{\isachardot}{\kern0pt}\ t\ {\isacharequal}{\kern0pt}\ True\ {\isasymor}\ t\ {\isacharequal}{\kern0pt}\ False{\isachardoublequoteclose}\ \isakeywordTWO{and}\isanewline}%
\SNIP{axiomatization:where-2}{%
\ \ imp{\isacharunderscore}{\kern0pt}antisym{\isacharcolon}{\kern0pt}\ {\isachardoublequoteopen}{\isasymforall}t\isactrlsub {\isadigit{1}}\ t\isactrlsub {\isadigit{2}}{\isachardot}{\kern0pt}\ {\isacharparenleft}{\kern0pt}t\isactrlsub {\isadigit{1}}\ {\isasymlongrightarrow}\ t\isactrlsub {\isadigit{2}}{\isacharparenright}{\kern0pt}\ {\isasymlongrightarrow}\ {\isacharparenleft}{\kern0pt}t\isactrlsub {\isadigit{2}}\ {\isasymlongrightarrow}\ t\isactrlsub {\isadigit{1}}{\isacharparenright}{\kern0pt}\ {\isasymlongrightarrow}\ {\isacharparenleft}{\kern0pt}t\isactrlsub {\isadigit{1}}\ {\isacharequal}{\kern0pt}\ t\isactrlsub {\isadigit{2}}{\isacharparenright}{\kern0pt}{\isachardoublequoteclose}\ \isakeywordTWO{and}\isanewline}%
\SNIP{axiomatization:where-3}{%
\ \ eta{\isacharcolon}{\kern0pt}\ {\isachardoublequoteopen}{\isasymforall}t{\isachardot}{\kern0pt}\ {\isacharparenleft}{\kern0pt}{\isasymlambda}x{\isachardot}{\kern0pt}\ t\ x{\isacharparenright}{\kern0pt}\ {\isacharequal}{\kern0pt}\ t{\isachardoublequoteclose}}%
\SNIP{axiomatization:where-4}{%
\setisabellecontext{Scratch}%
\isamarkupfalse%
\ \isakeywordTWO{and}\isanewline}%
\SNIP{axiomatization:where-5}{%
\ \ select{\isacharcolon}{\kern0pt}\ {\isachardoublequoteopen}{\isasymforall}P{\isacharcolon}{\kern0pt}{\isacharcolon}{\kern0pt}{\isacharprime}{\kern0pt}a\ {\isasymRightarrow}\ bool{\isachardot}{\kern0pt}\ P\ x\ {\isasymlongrightarrow}\ P\ {\isacharparenleft}{\kern0pt}SOME\ x{\isachardot}{\kern0pt}\ P\ x{\isacharparenright}{\kern0pt}{\isachardoublequoteclose}\ \isakeywordTWO{and}\isanewline}%
\SNIP{axiomatization:where-6}{%
\ \ infinity{\isacharcolon}{\kern0pt}\ {\isachardoublequoteopen}{\isasymexists}{\isacharparenleft}{\kern0pt}z\ {\isacharcolon}{\kern0pt}{\isacharcolon}{\kern0pt}\ ind{\isacharparenright}{\kern0pt}\ {\isacharparenleft}{\kern0pt}f{\isacharcolon}{\kern0pt}{\isacharcolon}{\kern0pt}ind\ {\isasymRightarrow}\ ind{\isacharparenright}{\kern0pt}{\isachardot}{\kern0pt}\ {\isacharparenleft}{\kern0pt}{\isasymforall}x{\isachardot}{\kern0pt}\ f\ x\ {\isasymnoteq}\ z{\isacharparenright}{\kern0pt}\ {\isasymand}\ {\isacharparenleft}{\kern0pt}{\isasymforall}x\ y{\isachardot}{\kern0pt}\ f\ x\ {\isacharequal}{\kern0pt}\ f\ y\ {\isasymlongrightarrow}\ x\ {\isacharequal}{\kern0pt}\ y{\isacharparenright}{\kern0pt}{\isachardoublequoteclose}}%
\SNIP{axiomatization:hol-0}{%
\setisabellecontext{Scratch}%
}%
\SNIP{axiomatization:hol-1}{%
\ \ refl{\isacharcolon}{\kern0pt}\ {\isachardoublequoteopen}t\ {\isacharequal}{\kern0pt}\ t{\isachardoublequoteclose}\ \isakeywordTWO{and}\isanewline}%
\SNIP{axiomatization:hol-2}{%
\ \ subst{\isacharcolon}{\kern0pt}\ {\isachardoublequoteopen}s\ {\isacharequal}{\kern0pt}\ t\ {\isasymLongrightarrow}\ P\ s\ {\isasymLongrightarrow}\ P\ t{\isachardoublequoteclose}\ \isakeywordTWO{and}\isanewline}%
\SNIP{axiomatization:hol-3}{%
\ \ ext{\isacharcolon}{\kern0pt}\ {\isachardoublequoteopen}{\isacharparenleft}{\kern0pt}{\isasymAnd}x{\isachardot}{\kern0pt}\ f\ x\ {\isacharequal}{\kern0pt}\ g\ x{\isacharparenright}{\kern0pt}\ {\isasymLongrightarrow}\ {\isacharparenleft}{\kern0pt}{\isasymlambda}x{\isachardot}{\kern0pt}\ f\ x{\isacharparenright}{\kern0pt}\ {\isacharequal}{\kern0pt}\ {\isacharparenleft}{\kern0pt}{\isasymlambda}x{\isachardot}{\kern0pt}\ g\ x{\isacharparenright}{\kern0pt}{\isachardoublequoteclose}}%
\SNIP{axiomatization:hol-4}{%
\setisabellecontext{Scratch}%
\isamarkupfalse%
\ \isakeywordTWO{and}\isanewline}%
\SNIP{axiomatization:hol-5}{%
\ \ eq{\isacharunderscore}{\kern0pt}reflection{\isacharcolon}{\kern0pt}\ {\isachardoublequoteopen}a\ {\isacharequal}{\kern0pt}\ b\ {\isasymLongrightarrow}\ a\ {\isasymequiv}\ b{\isachardoublequoteclose}\ \isakeywordTWO{and}\isanewline}%
\SNIP{axiomatization:hol-6}{%
\ \ impI{\isacharcolon}{\kern0pt}\ {\isachardoublequoteopen}{\isacharparenleft}{\kern0pt}P\ {\isasymLongrightarrow}\ Q{\isacharparenright}{\kern0pt}\ {\isasymLongrightarrow}\ P\ {\isasymlongrightarrow}\ Q{\isachardoublequoteclose}\ \isakeywordTWO{and}\isanewline}%
\SNIP{axiomatization:hol-7}{%
\ \ mp{\isacharcolon}{\kern0pt}\ {\isachardoublequoteopen}{\isasymlbrakk}P\ {\isasymlongrightarrow}\ Q{\isacharsemicolon}{\kern0pt}\ P{\isasymrbrakk}\ {\isasymLongrightarrow}\ Q{\isachardoublequoteclose}\ \isakeywordTWO{and}\isanewline}%
\SNIP{axiomatization:hol-8}{%
\ \ True{\isacharunderscore}{\kern0pt}or{\isacharunderscore}{\kern0pt}False{\isacharcolon}{\kern0pt}\ {\isachardoublequoteopen}P\ {\isacharequal}{\kern0pt}\ True\ {\isasymor}\ P\ {\isacharequal}{\kern0pt}\ False{\isachardoublequoteclose}\ \isakeywordTWO{and}\isanewline}%
\SNIP{axiomatization:hol-9}{%
\ \ the{\isacharunderscore}{\kern0pt}eq{\isacharunderscore}{\kern0pt}trivial{\isacharcolon}{\kern0pt}\ {\isachardoublequoteopen}{\isacharparenleft}{\kern0pt}THE\ x{\isachardot}{\kern0pt}\ x\ {\isacharequal}{\kern0pt}\ a{\isacharparenright}{\kern0pt}\ {\isacharequal}{\kern0pt}\ {\isacharparenleft}{\kern0pt}a{\isacharcolon}{\kern0pt}{\isacharcolon}{\kern0pt}{\isacharprime}{\kern0pt}a{\isacharparenright}{\kern0pt}{\isachardoublequoteclose}\ \isakeywordTWO{and}\isanewline}%
\SNIP{axiomatization:hol-10}{%
\ \ Suc{\isacharunderscore}{\kern0pt}Rep{\isacharunderscore}{\kern0pt}inject{\isacharcolon}{\kern0pt}\ {\isachardoublequoteopen}Suc{\isacharunderscore}{\kern0pt}Rep\ x\ {\isacharequal}{\kern0pt}\ Suc{\isacharunderscore}{\kern0pt}Rep\ y\ {\isasymLongrightarrow}\ x\ {\isacharequal}{\kern0pt}\ y{\isachardoublequoteclose}\ \isakeywordTWO{and}\isanewline}%
\SNIP{axiomatization:hol-11}{%
\ \ Suc{\isacharunderscore}{\kern0pt}Rep{\isacharunderscore}{\kern0pt}not{\isacharunderscore}{\kern0pt}Zero{\isacharunderscore}{\kern0pt}Rep{\isacharcolon}{\kern0pt}\ {\isachardoublequoteopen}Suc{\isacharunderscore}{\kern0pt}Rep\ x\ {\isasymnoteq}\ Zero{\isacharunderscore}{\kern0pt}Rep{\isachardoublequoteclose}}%

\def\isadelimdocument{}

\def\isadelimproof{}\def\endisadelimproof{}
\def\isatagproof{}\def\endisatagproof{}
\def\isafoldproof{}

\newenvironment{snipenv}
{\begin{isabellebody}\begin{adjustwidth}{1em}{1em}}
{\end{adjustwidth}\normalsize\end{isabellebody}\noindent}
\newcommand{\GetSnip}[1]{%
    \ifcsname snippet--#1\endcsname%
        \csname snippet--#1\endcsname%
    \else%
        \PackageWarning{snips}{Snippet ``#1'' is undefined.}%
        \emph{Warning: Snippet ``#1'' is undefined.}%
    \fi%
}

\newcommand{\Snippet}[1]{{%
  \newcount\i
  \i=0
  \loop
    \GetSnip{#1-\the\i}%
    \advance \i 1
  \ifcsname snippet--#1-\the\i\endcsname
  \repeat
}}

\newcommand{\SnippetPart}[3]{{%
  \newcount\i
  \i=#1
  \loop
    \ifnum \i=#2
      \renewcommand{\isanewline}{}%
    \fi
    \GetSnip{#3-\the\i}%
    \advance \i 1
    \ifnum \i>#2 {}
    \else \repeat
}}

\title{MiniHOL: A Minimal Object Logic for Teaching Practical Formalisation Work in Isabelle/HOL}
\author{Terru Stübinger \qquad\qquad Henriette Färber
\institute{Karlsruhe Institute of Technology (KIT)\\ Karlsruhe, Germany}
\email{\{stuebinger,henriette.faerber\}@kit.edu}
}

\usepackage{amsbsy}
\usepackage{eucal}

\makeatletter
\let\thetitle\@title
\makeatother
\def\titlerunning{\thetitle}
\def\authorrunning{T. Stübinger, H. Färber}

\def\cQ{\boldsymbol{\mathcal{Q}}}

\makeatletter
\def\ifemptyarg#1{%
  \if\relax\detokenize{#1}\relax % H. Oberdiek
    \expandafter\@firstoftwo
  \else
    \expandafter\@secondoftwo
  \fi}
\makeatother

\newcounter{todoListItemS}

\def\commStr{Comm}
\def\todoStr{Todo}

\newcommand{\defineCommMacro}[2]{%
  \expandafter\newcommand\csname #1\commStr\endcsname[2][]{%
\ifemptyarg{##1}{% #1 empty
  \vspace{0.5em}
  \stepcounter{todoListItemS}
        \todo[inline,bordercolor=#2]{%
        \textbf{{\color{#2}Comment~[\uppercase{#1}~\thetodoListItemS]:}}~##2%
        }
  \vspace{0.5em
  }}{% #1 not empty (i.e. explicit caption provided to use math etc. inside note)
  \vspace{0.5em}
    \stepcounter{todoListItemS}
        \todo[%
        		inline,
		bordercolor=#2,
		caption={\textbf{{\color{#2}Comment~[\uppercase{#1}~\thetodoListItemS]:~##1}}}
	]{%
        \textbf{{\color{#2}Comment~[\uppercase{#1}~\thetodoListItemS]:}}~##2%
        }
  \vspace{0.5em}
        }
        }}

\newcommand{\defineTodoMacro}[2]{%
  \expandafter\newcommand\csname #1\todoStr\endcsname[2][]{%
\ifemptyarg{##1}{% #1 empty
\stepcounter{todoListItemS}
  \vspace{0.5em}
        \todo[inline,bordercolor=#2]{%
        \textbf{{\color{#2}Todo~[\uppercase{#1}~\thetodoListItemS]:}}~##2%
        }
  \vspace{0.5em
  }}{% #1 not empty (i.e. explicit caption provided to use math etc. inside note)
  \stepcounter{todoListItemS}
  \vspace{0.5em}
        \todo[inline,bordercolor=#2, caption={\textbf{{\color{#2}Todo~[\uppercase{#1}~\thetodoListItemS]:~##1}}}]{%
        \textbf{{\color{#2}Todo~[\uppercase{#1}~\thetodoListItemS]:}}~##2%
        }
  \vspace{0.5em}
        }
        }
}

\usepackage[
    commandnameprefix=always,
    deletedmarkup=sout,
    ]{changes}

\newcommand{\changesAuthorSetup}[3]{%
\definechangesauthor[name={#1}, color=#3]{#2}
\expandafter\newcommand\csname#2A\endcsname[1]{%
    \added[id=#2]{##1}
}
\expandafter\newcommand\csname#2D\endcsname[1]{%
    \added[id=#2]{##1}
}
\expandafter\newcommand\csname#2R\endcsname[2]{%
    \added[id=#2]{##1}{##2}
}
}

\colorlet{TScolor}{violet!70!black}  %% color for notes etc.
\defineCommMacro{ts}{TScolor}
\defineTodoMacro{ts}{TScolor}
\changesAuthorSetup{T. Stübinger}{ts}{TScolor}

\begin{document}
\maketitle

\begin{abstract}

%% \begin{itemize}
%%   \item Short discussion of HOL and STS, and that it's the basis of Isabelle
%%     (``classic'': church, q0, ...)
%%   \item but: not quite so simple, of course isabelle uses a specific formulation
%%     (which it gets via Gordon, but also it has changed a few things)
%%   \item this complicates teaching: while people used to logic in general have little
%%     issue adapting, people new to all of it get overwhelmed
%%     (and even if the logic is clear, it is not clear e.g. which rules exist or how
%%     the theory was developed — isabelle claims this is not important and hidden by
%%     automation, which is mostly true, but as the advanced user will know, in practice
%%     it's not \emph{always} true)
%%   \item also: we aren't really interested in teaching logic, we're interested in
%%     teaching a tool. this is often maligned, but has its own set of challanges
%%     (also in terms of time)
%%   \item hence: keep everything together, and do a minimal introduction to HOL not
%%     in the meaning of a minimal variant, but a minial introduction to HOL-and-Isabelle
%%     at the same time, in sync, that gives useful understanding of how Isabelle actually
%%     behaves and how it can be used for practical verification projects
%% \end{itemize}

%% \tsComm{Frame this with a little more history; Isabelle is peculiar in particular
%% compared also with other approaches.}

Isabelle is a powerful generic proof assistant, usable with many different
\emph{object logics} but most commonly with Higher-Order Logic (HOL) as Isabelle/HOL.
It offers powerful proof automation (among a plethora of other features).
Ordinarily, this is a strong advantage of Isabelle in its use as a tool. However, at
the same time it presents
a challenge for teaching its use in formalising mathematics: powerful automation can easily obscure
the basic underlying mechanics of a proof assistant, and thus lead a beginner's
still-developing understanding astray. Likewise,
Isabelle's version of HOL has evolved significantly compared to the original to
the formulation it inherited from the formulations of Church's Simple Types through
Gordon's HOL, so referring to standard literature when discussing the behaviour
of Isabelle/HOL can sometimes raise more questions than it will answer.
To address both these issues, we introduce MiniHOL, a smaller, readable-for-beginners
version of the relevant low-level theory development in the actual object logic
implemented in Isabelle/HOL's core theory \texttt{HOL.thy}, and report on its
initial use in teaching and answering unexpected questions from students.
\end{abstract}

% Main argument:
% - automation is bad for teaching, actually
% - we should teach the actually-implemented version of the theory, not
%   one disconnected from it!

\section{Introduction}

%% - HOL is useful for formalised proving, e.g. HOL, HOL-light, Isabelle/HOL
%% - however: automation is useful for practical work
%% - but: automation hides details, and that makes it hard to teach those details
%% - (and we should teach those details!)
%% - hence: to teach Isabelle/HOL, need MiniHOL
%% - alicia's question give evidence for this
%% - this gives "grounding" to two kinds of students:
%%   - those who have seen logics and HOL before, they can learn the peculiarities of Isabelle/HOL;
%%     some of the axioms differ!
%%   - those who have not get a chance to take a view ``under the hood''
%% - used in course otherwise largely following concrete semantics book

Simple type theory~\cite{church}, also called Higher-Order Logic (HOL), has a long
and successful history as formal basis for interactive theorem proving, among others
being used in Mike Gordon's HOL~\cite{gordon}, HOL~Light~\cite{hollight} and
HOL4~\cite{hol4}, and perhaps now most widely used in Isabelle, which while in
principle a generic proof assistant, is commonly used with its version of HOL as
Isabelle/HOL~\cite{isabelle}.

Over this history, much work has been done to build helpful automation to allow
---as far as is practicable---a mathematician to do high-level reasoning as they are
accustomed to do on paper, while the tedious details of the underlying formal
encodings into HOL are hidden away~\cite{makarius,datatypes}. Nevertheless,
what is possible to state and prove in modern Isabelle/HOL is no more than what
can be said in the underlying logic: while the automation allows working on a higher level
of abstraction, experience shows that this high abstraction is not always perfect, and sometimes
if the proof assistant behaves strangely, it is necessary to investigate
what has happened down below.

This presents a challenge when introducing students new to interactive theorem
proving to the use of such an interactive theorem prover: if only taught the
high-level constructs at first, they are liable to eventually hit harder, ``arcane''
cases, presenting them with details they have never before seen. On the other hand,
an introduction which begins by presenting only seldom-used and inconvenient
low-level features is unlikely to spark enthusiasm in motivated students.

Additionally, focusing only on high-level constructs can easily obscure the process of
formalisation itself, thus leaving open many questions about the
justification of the concepts involved. We illustrate this by the following
questions, paraphrased from those of a student in an earlier course at our
institution in which was presented a short overview of Isabelle/HOL:

\begin{enumerate}
    \item[$(1)$] We had mentioned (but not explained in detail) that
    there is a standard semantics for HOL.
    Was this still valid for Isabelle, and its extensions over more standard
    formulation's such as the \(\cQ_0\) system of Andrews~\cite{andrews}? (In fact it is not, and giving a new argument for its consistency was only answered by
    Kun{\v{c}}ar and Popescu ~\cite{kuncar})
  \item[$(2)$] How are newly-defined types justified, as the axioms (and our short lecture) made no mention of how new types could be introduced?
  \item[$(3)$] Why are there so many more axioms than were mentioned in the lecture
    (which had followed the simpler presentation of Mike Gordon~\cite{gordon} rather than % TODO: Q0?
    the theory implemented in Isabelle)?
\end{enumerate}

%% At the same time, through discussions with students who had used Isabelle already
%% in project work independent of any formal course, we collected various questions
%% and unclarities they had encountered upon their initial exposure to Isabelle/HOL:

%% \begin{itemize}
%%   \item If functions are supposed to always terminate, then why is it okay to
%%     define functions employing pattern-matching which leaves some cases undefined?
%%   \item TODO inductives? something about auto/simp tactic?
%%   \item TODO induction rules, where do these come from
%%   \item If datatypes are such a basic concept, what is Isabelle ``actually doing''
%%     in the often multiple seconds it takes to accept such definitions, especially
%%     if they are large or concern mutually recursive types?
%% \end{itemize}

As we had already been decided to offer a new ``theorem proving lab''
practical course in the following semester, we thus had our work cut out for us:
How could we satisfactorily answer such questions
when introducing Isabelle, also our proof assistant of choice for the new course?

We decided that for a practical course question $(1)$ was out of scope,
choosing instead to merely refer to the relevant literature~\cite{kuncar}; thus the question
of soundness, consistency and completeness of Isabelle/HOL's logic were not treated in the course,
whose aim was rather to teach the practical process of formalising mathematics
in Isabelle, as a theorem prover with sophisticated proof automation.
The second
could be adequately explained once we reached type declarations in the course,
by mentioning that new types introduce further
axioms that justified by the fact that these (by syntactic necessity) will never
constitute anything but a conservative theory extension.

However, $(3)$ deserves deeper attention: how \emph{can} one introduce the
logical foundations of a large and inevitably complicated proof assistant, ideally
so as to minimise obscuring low-level details, without loosing sight of conveying the
many uses of high-level machinery?

\subsection{Related Work and Existing Course Material}

%% \tsComm{Start with concrete semantics, }

% concrete semantics: default introduction, how to teach
% also: literature on how to teach logic, but we aren't really here for that
% (we teach rigorous proofs as a side-effect)
%

The standard introduction to practical work with Isabelle/HOL is the \emph{Concrete Semantics}
book~\cite{concrete-semantics}, which introduces first the interactive theorem
prover, to then use it for an introduction into the study of program
semantics. Nipkow et al. give their book the slogan ``No more LSD-trip proofs'':
the main motivation for the use of an interactive theorem prover is in enforcing
rigorous formal reasoning in the course, with experience gained in use of Isabelle/HOL
a welcome side-effect. A similar approach, with the motivation in a different
subject matter, is likewise pursued by Nipkow et al. in their introduction to functional
data structures~\cite{fds}: in both cases,
the subject of the introduction is the \emph{use} of Isabelle as an interactive
theorem prover, illustrated by its applied use in a particular subject area.

%% Often, referring merely to similar systems in the literature is of course (especially considering
%% constraints of time and length) sufficient, especially if the main use of Isabelle
%% in the course is to enforce rigour in the introduction of another topic in a formalised manner.
%% Many ``standard'' introductions take this course; as a (clearly non-exhaustive) list,
%% Nipkow and Klein use Isabelle to introduce Program Semantics~\cite{concrete-semantics},
%% Nipkow et al. to introduce functional data structures~\cite{fds}. The focus of such courses is
%% clearly in enforcing rigorous formal reasoning in their
%% subject: ``No more LSD-trip proofs'' \cite{nipkow-teaching}. Education in the use of a proof
%% assistant is then a (of course desired, sometimes even advertised in the course description) side effect of the course's main topic's introduction.

Of course, Isabelle is also very well suited for teaching one subject of
particular relevancy to itself, which is logic (and in particular Higher-Order Logic)
itself. This is the motivation of Villadsen et
al~\cite{asta2}, who use Isabelle in an introduction to propositional logic, and of Lund
and Villadsen~\cite{teaching-hol}, who formulate a minimal version of higher-order
logic, again in Isabelle, specifically intended for teaching. However, these approaches
differ in their aim from ours in their use of Isabelle: the formulation,
development, and teaching of the theory of higher-order logic (be it informally on-paper or
formalised in another logical system such as that provided by Isabelle/HOL) is
distinct from the problem of how to teach the practical use of an existing
and established particular system in its particular implementation, which, be it through
historical reasons, engineering trade-offs, or various additional particular
features, is neither as elegantly formulated nor as easily explained as its
more standard relatives found in the literature. % TODO: maybe a place to cite q0?

%% \tsComm{Aim needs to be clearer: I'm not interested in any meta-properies, such
%% as proving soundness/completeness à la q0 as in Asta's thing. But at the same time
%% it's definitely related work, too}

%% However, these differ from ours in
%% their aim, which is to introduce students into the subject of (propositional,
%% first-order, or higher-order) logic more generally; as such they feel no
%% particular alliance to the specific version implemented in Isabelle/HOL, and use
%% differing (and perhaps more elegant) axioms as their basis.

%% \tsComm{More differentiation with Villadsen, q0, ...; we are tool-oriented in a way they
%% are not. Related work, hence, is teaching ressources for Isabelle more than resources for
%% teaching logic}
%% \tsTodo{contrast A Formulation of Classical Higher-Order Logic in Isabelle/Pure (+ add more works in that direction)}

When we say that our motivation is teaching the \emph{use} of Isabelle, we
mean this in a very practical sense: although usually well-hidden, there is much worth in
letting students glimpse at least a little (as much as time allows) into Isabelle's
inner workings, and develop also the beginnings of an intuition for its lower-level
encodings along with their understanding of its high-level tools.

\subsection{Points of Confusion}

Anecdotally, even within a single course, otherwise various heuristics will proliferate
among participants on how to deal with common unclarities, which we collected
from our own experience and from students who had (independently of any formal course)
already used Isabelle/HOL for their own project works:

\begin{itemize}
  \item When to use the object-level \(\longrightarrow\) and \(=\) vs their
    meta-level analogues \(\Longrightarrow\) and \(\equiv\)
  \item The implicit conversion of \texttt{bool} to \texttt{prop}
  \item The implicit quantification of variables in theorem
    statements and terms
  \item The behaviour of both \texttt{undefined} and undefined (missing) branches
    of functions and \texttt{case}-expressions
  \item The use of the description operators \texttt{The} and \texttt{Some}, and
    in particular the difference between them
  %% \item The behaviour of the simplifier, and in particular when to supply
  %%   facts with \texttt{using} or \texttt{add:} (or \texttt{intro:} and \texttt{elim:}
  %%   when using \texttt{auto})
\end{itemize}

While at the same time, various immediate questions one often encounters upon
initial introduction of the most frequently used high-level concepts are hard to answer:
\begin{itemize}
  \item If functions are supposed to always terminate, then why is it okay to
    define functions employing pattern-matching which leaves some cases undefined?
  \item As datatypes are seemingly a basic concept, what is Isabelle ``actually doing''
    in the often multiple seconds it takes to accept such definitions, especially
    if they are large or concern mutually recursive types?
  \item In the same vein, what do the ``proving introduction/elimination rules''
    messages mean when defining an inductive predicate?
\end{itemize}
We believe these are often symptoms of an underlying, deeper misunderstanding in the mental model
of Isabelle/HOL's functioning into which it is easy to fall for beginners:
their first experiences leave behind a confusion of which concepts are truly high-level abstractions over more
basic primitives, of which concepts are in fact primitive and which only
appear to be so on a cursory glance because it is convenient to pretend that they are
while performing high-level work. And while we can of course not
answer all such questions pre-emptively, we can strive to equip our
students with the tools to answer many of them, by explaining which constructs
we introduce actually are ``basic'' and which are not.

To do so, we need to show and explain
(albeit, to keep this manageable for a course, with some simplifications) the actual
behaviour and logic of Isabelle/HOL directly, as it is implemented, without the
familiar automation or powerful proof search.

For this, appeals to the existing literature or introductions into informal versions
of the logic are not necessarily helpful: standard formulations of Higher-Order
Logic, such as Andrew's~\cite{andrews} are of course intimately related to what
is implemented in Isabelle/HOL. However, the real as-implemented system is not
the same as what one would write on paper, and has made many changes and additions
not found in the usual introductions.

\section{MiniHOL}

\paragraph{Motivation}
Trivially, the only guaranteed up-to-date presentation of Isabelle's HOL is
Isabelle/HOL's implementation itself, particularly in the theories \texttt{HOL.thy},
\texttt{Nat.thy} and \texttt{Hilbert\_Choice.thy}. which together contain all
the ``basic'' features one would expect to find in a formulation of HOL like Church's Simple Types~\cite{church}
or Andrew's \(\cQ_0^\infty\)~\cite{andrews}. Taken together, we might call these
three theory files the \emph{core} of Isabelle/HOL.

One of Isabelle's great advantages lies in its architecture as a generic proof
assistant: very little is truly built-in to the system itself, and as such these core
files are, in principle, written in the same language as any other development
of Isabelle/HOL. Consequently are relatively accessible to anyone with some
familiarity with Isabelle, certainly much more so than if they were instead
implemented directly in Standard ML.

Nonetheless, they are still ill-suited for teaching beginners:
the basic axioms and theory development are spread out over multiple files,
each many thousands of lines long, which also perform a large
amount of important but unrelated set-up work. While this is crucial to produce a
tool-rich object logic intended for practical, high-level work which usually
motivates the use of Isabelle/HOL in the first place,
for an introduction, it is better to at first omit all but the bare minimum
steps, so that the focus can remain on explaining
the fundamental theory and lemmas in more detail. At the same time, many
minor details in proofs are omitted, and the vast majority of basic lemmas are
proven simply by succinct but didactically unhelpful one-line calls to the \texttt{blast} proof method.

Hence we arrive at a two-fold motivation for a new object logic \texttt{MiniHOL.thy}: following
the actual core files as closely as is practicable in the names and formulation
of axioms, lemmas, and proofs, we want to cut out all the tool-specific machinery
which is not relevant to understand the core of the logic, while at the same time
expand on all the abbreviated proofs where we do find them relevant to show.
The result of this process is a theory \texttt{MiniHOL}, which fits into a single file and is
short enough that it can be fully presented in a regular 90 minute course session.

Choosing to implement a custom object logic also has other benefits:
it demonstrates precisely what is meant when we say that Isabelle is a \emph{generic}
proof assistant. At the same time it, removing all tool-specific set-up cuts access to
almost all proof automation, and proofs in MiniHOL are consequently written almost
entirely step-by-step by applying individual rules; the only automation available
(albeit now much less powerful) is the built-in simplifier, and we also include the \texttt{iprover}
proof method. The latter performs a very simple intuitionistic proof search with a given
set of rules, which we use to shorten a few of the more tedious proofs.

Many features are excluded: there are no type classes or locales,
 no code generation setup, no sophisticated
syntax presentation for terms, no \texttt{quickcheck} or \texttt{nitpick}, and
indeed very few of the features familiar from ``full'' Isabelle/HOL.
The aim is for it to be just large enough to provide a useful setting in which to
build up experience and intuition which they can easily transfer to real work
with Isabelle/HOL.

The remainder of this section gives a short overview of the contents of \texttt{MiniHOL.thy}
\footnote{Available at
\url{https://codeberg.org/stuebinm/minihol}. This repository is also archived at Software Heritage at \href{https://archive.softwareheritage.org/browse/snapshot/69c2690c07ee229d28d5122f161c90114b5a3de1/directory/}{swh:1:snp:69c2690c07ee229d28d5122f161c90114b5a3de1}.}.

\paragraph*{Bootstrap} We must accept some things as given, as they are part of
the ambient meta logic implemented by Isabelle/Pure. In particular, this includes
the lambda calculus, and a type \texttt{prop} of propositions, which as an object
logic we must instantiate, and do so with a type for booleans:

\pagebreak

\begin{snipenv}
\isakeywordONE{typedecl}\isamarkupfalse%
\ bool%
\isanewline
\isakeywordONE{judgment}\isamarkupfalse%
\ Trueprop\ {\isacharcolon}{\kern0pt}{\isacharcolon}{\kern0pt}\ {\isachardoublequoteopen}bool\ {\isasymRightarrow}\ prop{\isachardoublequoteclose}\ {\isacharparenleft}{\kern0pt}{\isacartoucheopen}{\isacharunderscore}{\kern0pt}{\isacartoucheclose}\ {\isadigit{5}}{\isacharparenright}{\kern0pt}%
\end{snipenv}

As in \texttt{HOL.thy}, we use an empty syntax declaration (\isacartoucheopen\isacharunderscore\isacartoucheclose),
meaning that whenever Isabelle expects a value of \texttt{prop}, such as in
definitions or theorem statements, we can now provide a value of \texttt{bool}
instead and do not have to write out an explicit conversion.

Understanding even just this automatic coercion is already very helpful, as it
clarifies the differences between how and where the meta-level $\Longrightarrow$
and $\equiv$ can and should be used, and where (namely exactly within larger
boolean terms) they will produce type errors, and object-level equivalents
\(\longrightarrow\) and \(=\) need to be used instead.

\paragraph*{Equality \& Implication} Then the next step is to set up those
object-level constructs:

\begin{snipenv}
\isakeywordONE{axiomatization}\isamarkupfalse%
\ \isanewline
\ \ implies\ {\isacharcolon}{\kern0pt}{\isacharcolon}{\kern0pt}\ {\isachardoublequoteopen}bool\ {\isasymRightarrow}\ bool\ {\isasymRightarrow}\ bool{\isachardoublequoteclose}\ {\isacharparenleft}{\kern0pt}\isakeywordTWO{infixr}\ {\isacartoucheopen}{\isasymlongrightarrow}{\isacartoucheclose}\ {\isadigit{2}}{\isadigit{5}}{\isacharparenright}{\kern0pt}\ \isakeywordTWO{and}\ \isanewline
\ \ eq\ {\isacharcolon}{\kern0pt}{\isacharcolon}{\kern0pt}\ {\isachardoublequoteopen}{\isacharprime}{\kern0pt}a\ {\isasymRightarrow}\ {\isacharprime}{\kern0pt}a\ {\isasymRightarrow}\ bool{\isachardoublequoteclose}\ {\isacharparenleft}{\kern0pt}\isakeywordTWO{infixr}\ {\isacartoucheopen}{\isacharequal}{\kern0pt}{\isacartoucheclose}\ {\isadigit{5}}{\isadigit{0}}{\isacharparenright}{\kern0pt}%
\end{snipenv}

\noindent We start with the object-level equality, denoted by $=$,
and postulate its reflexivity, that equal terms can be substituted, and its extensionality:

\begin{snipenv}
\isakeywordONE{axiomatization}\isamarkupfalse%
\ \isakeywordTWO{where}\isanewline
\ \ refl{\isacharcolon}{\kern0pt}\ {\isachardoublequoteopen}t\ {\isacharequal}{\kern0pt}\ t{\isachardoublequoteclose}\ \isakeywordTWO{and}\isanewline
\ \ subst{\isacharcolon}{\kern0pt}\ {\isachardoublequoteopen}s\ {\isacharequal}{\kern0pt}\ t\ {\isasymLongrightarrow}\ P\ s\ {\isasymLongrightarrow}\ P\ t{\isachardoublequoteclose}\ \isakeywordTWO{and}\isanewline
\ \ ext{\isacharcolon}{\kern0pt}\ {\isachardoublequoteopen}{\isacharparenleft}{\kern0pt}{\isasymAnd}x{\isachardot}{\kern0pt}\ f\ x\ {\isacharequal}{\kern0pt}\ g\ x{\isacharparenright}{\kern0pt}\ {\isasymLongrightarrow}\ {\isacharparenleft}{\kern0pt}{\isasymlambda}x{\isachardot}{\kern0pt}\ f\ x{\isacharparenright}{\kern0pt}\ {\isacharequal}{\kern0pt}\ {\isacharparenleft}{\kern0pt}{\isasymlambda}x{\isachardot}{\kern0pt}\ g\ x{\isacharparenright}{\kern0pt}{\isachardoublequoteclose}
\end{snipenv}

As Isabelle also has an equality $(\equiv)$ and implication $(\Longrightarrow)$
on the level of the meta-logic, the next three axioms connect these to
the HOL-level $=$ and $\longrightarrow$; in many traditional formulations, these are
instead inference rules. In either case, their effect is to force the
object-level constructs to coincide exactly with their meta-level
analogues, although we will only be able to prove this later on in the
development.

\begin{snipenv}
\isakeywordONE{axiomatization}\isamarkupfalse%
\ \isakeywordTWO{where}\isanewline
\ \ eq{\isacharunderscore}{\kern0pt}reflection{\isacharcolon}{\kern0pt}\ {\isachardoublequoteopen}a\ {\isacharequal}{\kern0pt}\ b\ {\isasymLongrightarrow}\ a\ {\isasymequiv}\ b{\isachardoublequoteclose}\ \isakeywordTWO{and}\isanewline
\ \ impI{\isacharcolon}{\kern0pt}\ {\isachardoublequoteopen}{\isacharparenleft}{\kern0pt}P\ {\isasymLongrightarrow}\ Q{\isacharparenright}{\kern0pt}\ {\isasymLongrightarrow}\ P\ {\isasymlongrightarrow}\ Q{\isachardoublequoteclose}\ \isakeywordTWO{and}\isanewline
\ \ mp{\isacharcolon}{\kern0pt}\ {\isachardoublequoteopen}{\isasymlbrakk}P\ {\isasymlongrightarrow}\ Q{\isacharsemicolon}{\kern0pt}\ P{\isasymrbrakk}\ {\isasymLongrightarrow}\ Q{\isachardoublequoteclose}%
\end{snipenv}

This is already enough to prove a few basic facts. We start with symmetry and
transitivity of the object-level equality $=$, providing ample opportunity to
discuss the fundamentals of using \texttt{rule}, \texttt{erule}, the
\texttt{assumption} proof method to make use of meta-level implication:
\begin{snipenv}
\isakeywordONE{lemma}\isamarkupfalse%
\ sym{\isacharcolon}{\kern0pt}\ {\isachardoublequoteopen}a\ {\isacharequal}{\kern0pt}\ b\ {\isasymLongrightarrow}\ b\ {\isacharequal}{\kern0pt}\ a{\isachardoublequoteclose}\isanewline
\isadelimproof
\endisadelimproof
\isatagproof
\isakeywordONE{proof}\isamarkupfalse%
\ {\isacharparenleft}{\kern0pt}rule\ subst{\isacharbrackleft}{\kern0pt}of\ a\ b\ {\isachardoublequoteopen}{\isasymlambda}x{\isachardot}{\kern0pt}\ x\ {\isacharequal}{\kern0pt}\ a{\isachardoublequoteclose}{\isacharbrackright}{\kern0pt}{\isacharparenright}{\kern0pt}\isanewline
\ \ \isakeywordTHREE{show}\isamarkupfalse%
\ {\isachardoublequoteopen}a\ {\isacharequal}{\kern0pt}\ b\ {\isasymLongrightarrow}\ a\ {\isacharequal}{\kern0pt}\ b{\isachardoublequoteclose}\ \isakeywordONE{by}\isamarkupfalse%
\ assumption\isanewline
\isakeywordONE{next}\isamarkupfalse%
\isanewline
\ \ \isakeywordTHREE{show}\isamarkupfalse%
\ {\isachardoublequoteopen}a\ {\isacharequal}{\kern0pt}\ a{\isachardoublequoteclose}\ \isakeywordONE{by}\isamarkupfalse%
\ {\isacharparenleft}{\kern0pt}rule\ refl{\isacharparenright}{\kern0pt}\isanewline
\isakeywordONE{qed}\isamarkupfalse%
\endisatagproof
\isanewline\isanewline
\isakeywordONE{lemma}\isamarkupfalse%
\ trans{\isacharcolon}{\kern0pt}\ {\isachardoublequoteopen}r\ {\isacharequal}{\kern0pt}\ s\ {\isasymLongrightarrow}\ s\ {\isacharequal}{\kern0pt}\ t\ {\isasymLongrightarrow}\ r\ {\isacharequal}{\kern0pt}\ t{\isachardoublequoteclose}\isanewline
\isatagproof
\ \ \isakeywordONE{by}\isamarkupfalse%
\ {\isacharparenleft}{\kern0pt}erule\ subst{\isacharparenright}{\kern0pt}%
\endisatagproof
{\isafoldproof}%
\isanewline\isanewline
\isadelimproof
\isakeywordONE{lemma}\isamarkupfalse%
\ ext{\isacharprime}{\kern0pt}{\isacharcolon}{\kern0pt}\ \isakeywordTWO{assumes}\ {\isachardoublequoteopen}P\ {\isacharequal}{\kern0pt}\ Q{\isachardoublequoteclose}\ \isakeywordTWO{shows}\ {\isachardoublequoteopen}P\ x\ {\isasymequiv}\ Q\ x{\isachardoublequoteclose}\isanewline
\isadelimproof
\endisadelimproof
\isatagproof
\isakeywordONE{proof}\isamarkupfalse%
\ {\isacharminus}{\kern0pt}\isanewline
\ \ \isakeywordONE{have}\isamarkupfalse%
\ {\isachardoublequoteopen}P\ x\ {\isacharequal}{\kern0pt}\ P\ x{\isachardoublequoteclose}\ \isanewline
\ \ \ \ \isakeywordONE{by}\isamarkupfalse%
\ {\isacharparenleft}{\kern0pt}rule\ refl{\isacharparenright}{\kern0pt}\isanewline
\ \ \isakeywordONE{from}\isamarkupfalse%
\ {\isacartoucheopen}P\ {\isacharequal}{\kern0pt}\ Q{\isacartoucheclose}\ \isakeywordONE{have}\isamarkupfalse%
\ {\isachardoublequoteopen}P\ x\ {\isacharequal}{\kern0pt}\ Q\ x{\isachardoublequoteclose}\isanewline
\ \ \ \ \isakeywordONE{by}\isamarkupfalse%
\ {\isacharparenleft}{\kern0pt}rule\ subst{\isacharparenright}{\kern0pt}\isanewline
\ \ \ \ \ \ \ {\isacharparenleft}{\kern0pt}rule\ {\isacartoucheopen}P\ x\ {\isacharequal}{\kern0pt}\ P\ x{\isacartoucheclose}{\isacharparenright}{\kern0pt}\isanewline
\ \ \isakeywordTHREE{thus}\isamarkupfalse%
\ {\isachardoublequoteopen}P\ x\ {\isasymequiv}\ Q\ x{\isachardoublequoteclose}\isanewline
\ \ \ \ \isakeywordONE{by}\isamarkupfalse%
\ {\isacharparenleft}{\kern0pt}rule\ eq{\isacharunderscore}{\kern0pt}reflection{\isacharparenright}{\kern0pt}\isanewline
\isakeywordONE{qed}\isamarkupfalse%
\end{snipenv}

Note that we could have also proven symmetry of ``\(=\)'' by \texttt{(erule
 subst; rule refl)}, but did not choose to do so: first, to make the structure
more obviously apparent, but also to take the opportunity to explain the
explicit
instantiation of schematic variables where unification does not
give the desired result in the use of the substitution rule, so as to
demonstrate what to do in cases where one feels ``stuck'' in a proof and
finding an alternative formulation which works as expected might not be as
easy.

By contrast, for transitivity we show that unification with the substitution
rule via \texttt{erule} can do the entire proof in one step.

At this point, it is also instructive to prove some basic statements to demonstrate that these operators behave as expected, e.g.

\begin{snipenv}
\isakeywordONE{lemma}\isamarkupfalse%
\ meta{\isacharunderscore}{\kern0pt}eq{\isacharunderscore}{\kern0pt}to{\isacharunderscore}{\kern0pt}obj{\isacharunderscore}{\kern0pt}eq{\isacharcolon}{\kern0pt}\ {\isachardoublequoteopen}a\ {\isasymequiv}\ b\ {\isasymLongrightarrow}\ a\ {\isacharequal}{\kern0pt}\ b{\isachardoublequoteclose}\isanewline
\isadelimproof
\endisadelimproof
\isatagproof
\isakeywordONE{proof}\isamarkupfalse%
\ {\isacharminus}{\kern0pt}\ \isanewline
\ \ \isakeywordTHREE{assume}\isamarkupfalse%
\ {\isachardoublequoteopen}a\ {\isasymequiv}\ b{\isachardoublequoteclose}\isanewline
\ \ \isakeywordTHREE{show}\isamarkupfalse%
\ {\isachardoublequoteopen}a\ {\isacharequal}{\kern0pt}\ b{\isachardoublequoteclose}\isanewline
\ \ \ \ \isakeywordONE{unfolding}\isamarkupfalse%
\ {\isacartoucheopen}a\ {\isasymequiv}\ b{\isacartoucheclose}\ \isakeywordONE{by}\isamarkupfalse%
\ {\isacharparenleft}{\kern0pt}rule\ refl{\isacharparenright}{\kern0pt}\isanewline
\isakeywordONE{qed}\isamarkupfalse%
\endisatagproof
\end{snipenv}

\noindent and reassure ourselves that meta-level constructs and object-level analogues behave (as far as it is already provable) in the same way.

\paragraph*{Booleans}
The basic truth values, connectives, and quantifiers can be defined, starting
with \texttt{True}:

\begin{snipenv}
\isakeywordONE{definition}\isamarkupfalse%
\ True\ {\isacharcolon}{\kern0pt}{\isacharcolon}{\kern0pt}\ bool
\isakeywordTWO{where}\ {\isachardoublequoteopen}True\ {\isasymequiv}\ {\isacharparenleft}{\kern0pt}{\isasymlambda}x{\isacharcolon}{\kern0pt}{\isacharcolon}{\kern0pt}bool{\isachardot}{\kern0pt}\ x{\isacharparenright}{\kern0pt}\ {\isacharequal}{\kern0pt}\ {\isacharparenleft}{\kern0pt}{\isasymlambda}x{\isachardot}{\kern0pt}\ x{\isacharparenright}{\kern0pt}{\isachardoublequoteclose}\isanewline

\isakeywordONE{lemma}\isamarkupfalse%
\ TrueI{\isacharcolon}{\kern0pt}\ True\isanewline
\isadelimproof
\ \ %
\endisadelimproof
\isatagproof
\isakeywordONE{unfolding}\isamarkupfalse%
\ True{\isacharunderscore}{\kern0pt}def\ \isanewline
\ \ \isakeywordONE{by}\isamarkupfalse%
\ {\isacharparenleft}{\kern0pt}rule\ refl{\isacharparenright}{\kern0pt}%
\endisatagproof
{\isafoldproof}%
\isadelimproof
\end{snipenv}

Again, it is useful to emphasise that \texttt{True} is not at all built in,
and its introduction rule is not postulated, but proven from a definition.
In particular, this answers what one should do in situations where Isabelle's
proof state window displays a single subgoal \texttt{True}, a situation
which frequently confuses beginners who expect no such distinction between
a proven theorem and the fact that the theorem is true.

\begin{snipenv}
\isakeywordONE{lemma}\isamarkupfalse%
\ eqTrueE{\isacharcolon}{\kern0pt}\ {\isachardoublequoteopen}P\ {\isacharequal}{\kern0pt}\ True\ {\isasymLongrightarrow}\ P{\isachardoublequoteclose}\isanewline
\isadelimproof
\endisadelimproof
\isatagproof
\isakeywordONE{proof}\isamarkupfalse%
\ {\isacharparenleft}{\kern0pt}rule\ subst{\isacharbrackleft}{\kern0pt}of\ {\isacharunderscore}{\kern0pt}\ {\isacharunderscore}{\kern0pt}\ {\isachardoublequoteopen}{\isasymlambda}x{\isachardot}{\kern0pt}\ x{\isachardoublequoteclose}{\isacharbrackright}{\kern0pt}{\isacharparenright}{\kern0pt}\ \isanewline
\ \ \isakeywordTHREE{show}\isamarkupfalse%
\ {\isachardoublequoteopen}P\ {\isacharequal}{\kern0pt}\ True\ {\isasymLongrightarrow}\ True\ {\isacharequal}{\kern0pt}\ P{\isachardoublequoteclose}\isanewline
\ \ \ \ \isakeywordONE{by}\isamarkupfalse%
\ {\isacharparenleft}{\kern0pt}erule\ sym{\isacharparenright}{\kern0pt}\isanewline
\isakeywordONE{next}\isamarkupfalse%
\isanewline
\ \ \isakeywordTHREE{show}\isamarkupfalse%
\ {\isachardoublequoteopen}P\ {\isacharequal}{\kern0pt}\ True\ {\isasymLongrightarrow}\ True{\isachardoublequoteclose}\isanewline
\ \ \ \ \isakeywordONE{using}\isamarkupfalse%
\ TrueI\ \isakeywordONE{by}\isamarkupfalse%
\ assumption\isanewline
\isakeywordONE{qed}\isamarkupfalse%
\endisatagproof
\end{snipenv}

\noindent Universal quantification and its elimination rule follows once we know how to say that something is true:

\begin{snipenv}
\isakeywordONE{definition}\isamarkupfalse%
\ All\ {\isacharcolon}{\kern0pt}{\isacharcolon}{\kern0pt}\ {\isachardoublequoteopen}{\isacharparenleft}{\kern0pt}{\isacharprime}{\kern0pt}a\ {\isasymRightarrow}\ bool{\isacharparenright}{\kern0pt}\ {\isasymRightarrow}\ bool{\isachardoublequoteclose}\ {\isacharparenleft}{\kern0pt}\isakeywordTWO{binder}\ {\isacartoucheopen}{\isasymforall}{\isacartoucheclose}\ {\isadigit{1}}{\isadigit{0}}{\isacharparenright}{\kern0pt}\isanewline
\ \ \isakeywordTWO{where}\ {\isachardoublequoteopen}{\isasymforall}x{\isachardot}{\kern0pt}\ P\ x\ {\isasymequiv}\ P\ {\isacharequal}{\kern0pt}\ {\isacharparenleft}{\kern0pt}{\isasymlambda}x{\isachardot}{\kern0pt}\ True{\isacharparenright}{\kern0pt}{\isachardoublequoteclose}
\isanewline\isanewline
\isakeywordONE{lemma}\isamarkupfalse%
\ AllE{\isacharcolon}{\kern0pt}\ {\isachardoublequoteopen}{\isasymforall}x{\isachardot}{\kern0pt}\ P\ x\ {\isasymLongrightarrow}\ P\ x{\isachardoublequoteclose}\isanewline
\isadelimproof
\ \ %
\endisadelimproof
\isatagproof
\isakeywordONE{unfolding}\isamarkupfalse%
\ All{\isacharunderscore}{\kern0pt}def\isanewline
\ \ \isakeywordONE{by}\isamarkupfalse%
\ {\isacharparenleft}{\kern0pt}simp\ add{\isacharcolon}{\kern0pt}\ ext{\isacharprime}{\kern0pt}{\isacharbrackleft}{\kern0pt}of\ P\ {\isachardoublequoteopen}{\isasymlambda}x{\isachardot}{\kern0pt}\ True{\isachardoublequoteclose}\ x{\isacharbrackright}{\kern0pt}{\isacharparenright}{\kern0pt}\isanewline
\ \ \ \ \ {\isacharparenleft}{\kern0pt}rule\ TrueI{\isacharparenright}{\kern0pt}%
\endisatagproof
{\isafoldproof}%
\isadelimproof
\end{snipenv}

\noindent Now we can define \texttt{False} and prove its elimination rule:

\begin{snipenv}
\isakeywordONE{definition}\isamarkupfalse%
\ False\ {\isacharcolon}{\kern0pt}{\isacharcolon}{\kern0pt}\ bool
\isakeywordTWO{where}\ {\isachardoublequoteopen}False\ {\isasymequiv}\ {\isasymforall}P{\isachardot}{\kern0pt}\ P{\isachardoublequoteclose}
\isanewline\isanewline
\isakeywordONE{lemma}\isamarkupfalse%
\ FalseE{\isacharcolon}{\kern0pt}\isanewline
\ \ \isakeywordTWO{assumes}\ {\isachardoublequoteopen}False{\isachardoublequoteclose}\isanewline
\ \ \isakeywordTWO{shows}\ A\isanewline
\isadelimproof
\endisadelimproof
\isatagproof
\isakeywordONE{proof}\isamarkupfalse%
\ {\isacharminus}{\kern0pt}\isanewline
\ \ \isakeywordONE{from}\isamarkupfalse%
\ {\isacartoucheopen}False{\isacartoucheclose}\ \isakeywordONE{have}\isamarkupfalse%
\ {\isachardoublequoteopen}{\isasymforall}A{\isachardot}{\kern0pt}\ A{\isachardoublequoteclose}\ \isanewline
\ \ \ \ \isakeywordONE{by}\isamarkupfalse%
\ {\isacharparenleft}{\kern0pt}simp\ only{\isacharcolon}{\kern0pt}\ False{\isacharunderscore}{\kern0pt}def{\isacharparenright}{\kern0pt}\isanewline
\ \ \isakeywordONE{then}\isamarkupfalse%
\ \isakeywordTHREE{show}\isamarkupfalse%
\ A\isanewline
\ \ \ \ \isakeywordONE{by}\isamarkupfalse%
\ {\isacharparenleft}{\kern0pt}rule\ AllE{\isacharparenright}{\kern0pt}\isanewline
\isakeywordONE{qed}\isamarkupfalse%
\endisatagproof
\end{snipenv}

Finally, the existential quantifier.  Until 2001~\cite{isabelle-changeset}, Isabelle/HOL still used the same definitions as Gordon's formulation~\cite{gordon},
which defines \(\exists x.\ P\ x :\equiv P (\iota P)\) with the help of the
Hilbert choice operator \(\iota\)
(called \texttt{SOME} in Isabelle).
Seemingly in an effort to reduce the use of Choice in the core of Isabelle/HOL,
its definition was moved into its own theory \texttt{Hilbert\_Choice.thy},
and the quantifier redefined without its use. Unfortunately, it remains
unsupported to use Isabelle/HOL without Choice, so this change requires some
explanation for students who expected a different definition.

\begin{snipenv}
\isakeywordONE{definition}\isamarkupfalse%
\ Ex\ {\isacharcolon}{\kern0pt}{\isacharcolon}{\kern0pt}\ {\isachardoublequoteopen}{\isacharparenleft}{\kern0pt}{\isacharprime}{\kern0pt}a\ {\isasymRightarrow}\ bool{\isacharparenright}{\kern0pt}\ {\isasymRightarrow}\ bool{\isachardoublequoteclose}\ {\isacharparenleft}{\kern0pt}\isakeywordTWO{binder}\ {\isacartoucheopen}{\isasymexists}{\isacartoucheclose}\ {\isadigit{1}}{\isadigit{0}}{\isacharparenright}{\kern0pt}\isanewline
\ \ \isakeywordTWO{where}\ {\isachardoublequoteopen}{\isasymexists}x{\isachardot}{\kern0pt}\ P\ x\ {\isasymequiv}\ {\isasymforall}Q{\isachardot}{\kern0pt}\ {\isacharparenleft}{\kern0pt}{\isasymforall}x{\isachardot}{\kern0pt}\ P\ x\ {\isasymlongrightarrow}\ Q{\isacharparenright}{\kern0pt}\ {\isasymlongrightarrow}\ Q{\isachardoublequoteclose}%
\isadelimdocument
\end{snipenv}

A peculiarity of this definition is that we cannot yet prove
anything about it: that will require the introduction rule for \(\forall\),
which in turn first requires excluded middle.

\paragraph{Boolean Connectives} Stating excluded middle of course
requires disjunction, so we first proceed to the boolean connectives:

\begin{snipenv}
\isakeywordONE{definition}\isamarkupfalse%
\ conj\ {\isacharcolon}{\kern0pt}{\isacharcolon}{\kern0pt}\ {\isachardoublequoteopen}bool\ {\isasymRightarrow}\ bool\ {\isasymRightarrow}\ bool{\isachardoublequoteclose}\ \ {\isacharparenleft}{\kern0pt}\isakeywordTWO{infixr}\ {\isacartoucheopen}{\isasymand}{\isacartoucheclose}\ {\isadigit{3}}{\isadigit{5}}{\isacharparenright}{\kern0pt}\isanewline
\ \ \isakeywordTWO{where}\ and{\isacharunderscore}{\kern0pt}def{\isacharcolon}{\kern0pt}\ {\isachardoublequoteopen}P\ {\isasymand}\ Q\ {\isasymequiv}\ {\isasymforall}R{\isachardot}{\kern0pt}\ {\isacharparenleft}{\kern0pt}P\ {\isasymlongrightarrow}\ Q\ {\isasymlongrightarrow}\ R{\isacharparenright}{\kern0pt}\ {\isasymlongrightarrow}\ R{\isachardoublequoteclose}\isanewline
\isanewline
\isakeywordONE{definition}\isamarkupfalse%
\ disj\ {\isacharcolon}{\kern0pt}{\isacharcolon}{\kern0pt}\ {\isachardoublequoteopen}bool\ {\isasymRightarrow}\ bool\ {\isasymRightarrow}\ bool{\isachardoublequoteclose}\ \ {\isacharparenleft}{\kern0pt}\isakeywordTWO{infixr}\ {\isacartoucheopen}{\isasymor}{\isacartoucheclose}\ {\isadigit{3}}{\isadigit{0}}{\isacharparenright}{\kern0pt}\isanewline
\ \ \isakeywordTWO{where}\ or{\isacharunderscore}{\kern0pt}def{\isacharcolon}{\kern0pt}\ {\isachardoublequoteopen}P\ {\isasymor}\ Q\ {\isasymequiv}\ {\isasymforall}R{\isachardot}{\kern0pt}\ {\isacharparenleft}{\kern0pt}P\ {\isasymlongrightarrow}\ R{\isacharparenright}{\kern0pt}\ {\isasymlongrightarrow}\ {\isacharparenleft}{\kern0pt}Q\ {\isasymlongrightarrow}\ R{\isacharparenright}{\kern0pt}\ {\isasymlongrightarrow}\ R{\isachardoublequoteclose}
\end{snipenv}

\noindent We can already prove an elimination rule for disjunction. As these proofs are not suitable to demonstrate
any new fundamental technique not already covered
which could be explained in
our course, we instead use the proofs of Isabelle/HOL's core directly:

\begin{snipenv}
\isakeywordONE{lemma}\isamarkupfalse%
\ fun{\isacharunderscore}{\kern0pt}cong{\isacharcolon}{\kern0pt}\ {\isachardoublequoteopen}{\isacharparenleft}{\kern0pt}f\ {\isacharcolon}{\kern0pt}{\isacharcolon}{\kern0pt}\ {\isacharprime}{\kern0pt}a\ {\isasymRightarrow}\ {\isacharprime}{\kern0pt}b{\isacharparenright}{\kern0pt}\ {\isacharequal}{\kern0pt}\ g\ {\isasymLongrightarrow}\ f\ x\ {\isacharequal}{\kern0pt}\ g\ x{\isachardoublequoteclose}\isanewline
\endisadelimproof
\isatagproof
\ \ %
\isakeywordONE{by}\isamarkupfalse%
\ {\isacharparenleft}{\kern0pt}iprover\ intro{\isacharcolon}{\kern0pt}\ refl\ elim{\isacharcolon}{\kern0pt}\ subst{\isacharparenright}{\kern0pt}%
\endisatagproof
\isanewline\isanewline
\isakeywordONE{lemma}\isamarkupfalse%
\ spec{\isacharcolon}{\kern0pt}\ {\isachardoublequoteopen}{\isasymforall}x{\isacharcolon}{\kern0pt}{\isacharcolon}{\kern0pt}{\isacharprime}{\kern0pt}a{\isachardot}{\kern0pt}\ P\ x\ {\isasymLongrightarrow}\ P\ x{\isachardoublequoteclose}\isanewline
\isadelimproof
\ \ %
\endisadelimproof
\isatagproof
\isakeywordONE{unfolding}\isamarkupfalse%
\ All{\isacharunderscore}{\kern0pt}def\ \isakeywordONE{by}\isamarkupfalse%
\ {\isacharparenleft}{\kern0pt}iprover\ intro{\isacharcolon}{\kern0pt}\ eqTrueE\ fun{\isacharunderscore}{\kern0pt}cong{\isacharparenright}{\kern0pt}%
\endisatagproof
\isanewline\isanewline
\isakeywordONE{lemma}\isamarkupfalse%
\ disjE{\isacharcolon}{\kern0pt}\isanewline
\ \ \isakeywordTWO{assumes}\ major{\isacharcolon}{\kern0pt}\ {\isachardoublequoteopen}P\ {\isasymor}\ Q{\isachardoublequoteclose}\isanewline
\ \ \ \ \isakeywordTWO{and}\ minorP{\isacharcolon}{\kern0pt}\ {\isachardoublequoteopen}P\ {\isasymLongrightarrow}\ R{\isachardoublequoteclose}\isanewline
\ \ \ \ \isakeywordTWO{and}\ minorQ{\isacharcolon}{\kern0pt}\ {\isachardoublequoteopen}Q\ {\isasymLongrightarrow}\ R{\isachardoublequoteclose}\isanewline
\ \ \isakeywordTWO{shows}\ R\isanewline
\isatagproof
\isakeywordONE{by}\isamarkupfalse%
\ {\isacharparenleft}{\kern0pt}iprover\ intro{\isacharcolon}{\kern0pt}\ minorP\ minorQ\ impI\isanewline
\ \ \ \ \ \ major\ {\isacharbrackleft}{\kern0pt}unfolded\ or{\isacharunderscore}{\kern0pt}def{\isacharcomma}{\kern0pt}\ THEN\ spec{\isacharcomma}{\kern0pt}\ THEN\ mp{\isacharcomma}{\kern0pt}\ THEN\ mp{\isacharbrackright}{\kern0pt}{\isacharparenright}{\kern0pt}%
\endisatagproof
{\isafoldproof}%
\end{snipenv}

\paragraph*{Excluded Middle} Isabelle/HOL implements a classical logic, which now
that we have disjunction can be added as an axiom:

\begin{snipenv}
  \isakeywordONE{axiomatization}\isamarkupfalse%
\ \isakeywordTWO{where}\isanewline
\ \ True{\isacharunderscore}{\kern0pt}or{\isacharunderscore}{\kern0pt}False{\isacharcolon}{\kern0pt}\ {\isachardoublequoteopen}P\ {\isacharequal}{\kern0pt}\ True\ {\isasymor}\ P\ {\isacharequal}{\kern0pt}\ False{\isachardoublequoteclose}
\end{snipenv}

\noindent The immediate use of excluded middle in MiniHOL is that it suffices to prove the antisymmetry \texttt{iffI} of implication, which thus does not have to be
its own axiom:

\begin{snipenv} % TODO: maybe cut this one for length?
\isakeywordONE{lemma}\isamarkupfalse%
\ iffI{\isacharcolon}{\kern0pt}\isanewline
\ \ \isakeywordTWO{assumes}\ {\isachardoublequoteopen}P\ {\isasymLongrightarrow}\ Q{\isachardoublequoteclose}\ \isakeywordTWO{and}\ {\isachardoublequoteopen}Q\ {\isasymLongrightarrow}\ P{\isachardoublequoteclose}\isanewline
\ \ \isakeywordTWO{shows}\ {\isachardoublequoteopen}P\ {\isacharequal}{\kern0pt}\ Q{\isachardoublequoteclose}\isanewline
\isadelimproof
\endisadelimproof
\isatagproof
\isakeywordONE{proof}\isamarkupfalse%
\ {\isacharparenleft}{\kern0pt}rule\ disjE{\isacharbrackleft}{\kern0pt}OF\ True{\isacharunderscore}{\kern0pt}or{\isacharunderscore}{\kern0pt}False{\isacharbrackleft}{\kern0pt}of\ P{\isacharbrackright}{\kern0pt}{\isacharbrackright}{\kern0pt}{\isacharparenright}{\kern0pt}\isanewline
\ \ \isakeywordTHREE{assume}\isamarkupfalse%
\ {\isadigit{1}}{\isacharcolon}{\kern0pt}\ {\isachardoublequoteopen}P\ {\isacharequal}{\kern0pt}\ True{\isachardoublequoteclose}\isanewline
\ \ \isakeywordONE{note}\isamarkupfalse%
\ Q\ {\isacharequal}{\kern0pt}\ assms{\isacharparenleft}{\kern0pt}{\isadigit{1}}{\isacharparenright}{\kern0pt}{\isacharbrackleft}{\kern0pt}OF\ eqTrueE{\isacharbrackleft}{\kern0pt}OF\ this{\isacharbrackright}{\kern0pt}{\isacharbrackright}{\kern0pt}\isanewline
\ \ \isakeywordONE{from}\isamarkupfalse%
\ {\isadigit{1}}\ \isakeywordTHREE{show}\isamarkupfalse%
\ {\isacharquery}{\kern0pt}thesis\isanewline
\ \ \isakeywordONE{proof}\isamarkupfalse%
\ {\isacharparenleft}{\kern0pt}rule\ subst{\isacharbrackleft}{\kern0pt}OF\ sym{\isacharbrackright}{\kern0pt}{\isacharparenright}{\kern0pt}\isanewline
\ \ \ \ \isakeywordONE{from}\isamarkupfalse%
\ True{\isacharunderscore}{\kern0pt}or{\isacharunderscore}{\kern0pt}False{\isacharbrackleft}{\kern0pt}of\ Q{\isacharbrackright}{\kern0pt}\ \isakeywordTHREE{show}\isamarkupfalse%
\ {\isachardoublequoteopen}True\ {\isacharequal}{\kern0pt}\ Q{\isachardoublequoteclose}\isanewline
\ \ \ \ \isakeywordONE{proof}\isamarkupfalse%
\ {\isacharparenleft}{\kern0pt}rule\ disjE{\isacharparenright}{\kern0pt}\isanewline
\ \ \ \ \ \ \isakeywordTHREE{assume}\isamarkupfalse%
\ {\isachardoublequoteopen}Q\ {\isacharequal}{\kern0pt}\ True{\isachardoublequoteclose}\isanewline
\ \ \ \ \ \ \isakeywordTHREE{thus}\isamarkupfalse%
\ {\isacharquery}{\kern0pt}thesis\ \isakeywordONE{by}\isamarkupfalse%
{\isacharparenleft}{\kern0pt}rule\ sym{\isacharparenright}{\kern0pt}\isanewline
\ \ \ \ \isakeywordONE{next}\isamarkupfalse%
\isanewline
\ \ \ \ \ \ \isakeywordTHREE{assume}\isamarkupfalse%
\ {\isachardoublequoteopen}Q\ {\isacharequal}{\kern0pt}\ False{\isachardoublequoteclose}\isanewline
\ \ \ \ \ \ \isakeywordONE{with}\isamarkupfalse%
\ Q\ \isakeywordONE{have}\isamarkupfalse%
\ False\isanewline
\ \ \ \ \ \ \ \ \isakeywordONE{by}\isamarkupfalse%
\ {\isacharparenleft}{\kern0pt}iprover\ intro{\isacharcolon}{\kern0pt}\ subst{\isacharbrackleft}{\kern0pt}of\ Q\ False\ {\isachardoublequoteopen}{\isasymlambda}a{\isachardot}{\kern0pt}\ a{\isachardoublequoteclose}{\isacharbrackright}{\kern0pt}{\isacharparenright}{\kern0pt}\isanewline
\ \ \ \ \ \ \isakeywordTHREE{thus}\isamarkupfalse%
\ {\isacharquery}{\kern0pt}thesis\ \isakeywordONE{by}\isamarkupfalse%
\ {\isacharparenleft}{\kern0pt}rule\ FalseE{\isacharparenright}{\kern0pt}\isanewline
\ \ \ \ \isakeywordONE{qed}\isamarkupfalse%
\isanewline
\ \ \isakeywordONE{qed}\isamarkupfalse%
\isanewline
\isakeywordONE{next}\isamarkupfalse%
\isanewline
\ \ \isakeywordTHREE{assume}\isamarkupfalse%
\ {\isadigit{2}}{\isacharcolon}{\kern0pt}\ {\isachardoublequoteopen}P\ {\isacharequal}{\kern0pt}\ False{\isachardoublequoteclose}\isanewline
\ \ \isakeywordTHREE{thus}\isamarkupfalse%
\ {\isacharquery}{\kern0pt}thesis\isanewline
\ \ \isakeywordONE{proof}\isamarkupfalse%
\ {\isacharparenleft}{\kern0pt}rule\ subst{\isacharbrackleft}{\kern0pt}OF\ sym{\isacharbrackright}{\kern0pt}{\isacharparenright}{\kern0pt}\isanewline
\ \ \ \ \isakeywordONE{from}\isamarkupfalse%
\ True{\isacharunderscore}{\kern0pt}or{\isacharunderscore}{\kern0pt}False{\isacharbrackleft}{\kern0pt}of\ Q{\isacharbrackright}{\kern0pt}\ \isakeywordTHREE{show}\isamarkupfalse%
\ {\isachardoublequoteopen}False\ {\isacharequal}{\kern0pt}\ Q{\isachardoublequoteclose}\isanewline
\ \ \ \ \isakeywordONE{proof}\isamarkupfalse%
\ {\isacharparenleft}{\kern0pt}rule\ disjE{\isacharparenright}{\kern0pt}\isanewline
\ \ \ \ \ \ \isakeywordTHREE{assume}\isamarkupfalse%
\ {\isachardoublequoteopen}Q\ {\isacharequal}{\kern0pt}\ True{\isachardoublequoteclose}\isanewline
\ \ \ \ \ \ \isakeywordONE{from}\isamarkupfalse%
\ {\isadigit{2}}\ assms{\isacharparenleft}{\kern0pt}{\isadigit{2}}{\isacharparenright}{\kern0pt}{\isacharbrackleft}{\kern0pt}OF\ eqTrueE{\isacharbrackleft}{\kern0pt}OF\ this{\isacharbrackright}{\kern0pt}{\isacharbrackright}{\kern0pt}\ \isakeywordONE{have}\isamarkupfalse%
\ False\ \isakeywordONE{by}\isamarkupfalse%
\ {\isacharparenleft}{\kern0pt}rule\ iffD{\isadigit{1}}{\isacharparenright}{\kern0pt}\isanewline
\ \ \ \ \ \ \isakeywordTHREE{thus}\isamarkupfalse%
\ {\isacharquery}{\kern0pt}thesis\ \isakeywordONE{by}\isamarkupfalse%
\ {\isacharparenleft}{\kern0pt}rule\ FalseE{\isacharparenright}{\kern0pt}\isanewline
\ \ \ \ \isakeywordONE{next}\isamarkupfalse%
\isanewline
\ \ \ \ \ \ \isakeywordTHREE{assume}\isamarkupfalse%
\ {\isachardoublequoteopen}Q\ {\isacharequal}{\kern0pt}\ False{\isachardoublequoteclose}\isanewline
\ \ \ \ \ \ \isakeywordTHREE{thus}\isamarkupfalse%
\ {\isacharquery}{\kern0pt}thesis\ \isakeywordONE{by}\isamarkupfalse%
{\isacharparenleft}{\kern0pt}rule\ sym{\isacharparenright}{\kern0pt}\isanewline
\ \ \ \ \isakeywordONE{qed}\isamarkupfalse%
\isanewline
\ \ \isakeywordONE{qed}\isamarkupfalse%
\isanewline
\isakeywordONE{qed}\isamarkupfalse%
\endisatagproof
\end{snipenv}

\noindent And that in particular, this implies that anything which can be proven to be
\texttt{True} also holds as its own proposition:

\begin{snipenv}
\isakeywordONE{lemma}\isamarkupfalse%
\ eqTrueI{\isacharcolon}{\kern0pt}\ {\isachardoublequoteopen}P\ {\isasymLongrightarrow}\ P\ {\isacharequal}{\kern0pt}\ True{\isachardoublequoteclose}\isanewline
\isadelimproof
\endisadelimproof
\isatagproof
\isakeywordONE{proof}\isamarkupfalse%
\ {\isacharparenleft}{\kern0pt}rule\ iffI{\isacharparenright}{\kern0pt}\isanewline
\ \ \isakeywordTHREE{show}\isamarkupfalse%
\ {\isachardoublequoteopen}True{\isachardoublequoteclose}\ \isakeywordONE{by}\isamarkupfalse%
\ {\isacharparenleft}{\kern0pt}rule\ TrueI{\isacharparenright}{\kern0pt}\isanewline
\isakeywordONE{next}\isamarkupfalse%
\isanewline
\ \ \isakeywordTHREE{show}\isamarkupfalse%
\ {\isachardoublequoteopen}P\ {\isasymLongrightarrow}\ P{\isachardoublequoteclose}\ \isakeywordONE{{\isachardot}{\kern0pt}}\isamarkupfalse%
\isanewline
\isakeywordONE{qed}\isamarkupfalse%
\endisatagproof
\end{snipenv}

\noindent This collapsing of the \texttt{bool} type to just the two truth values also finally
allows deriving an introduction rule for \(\forall\), which so far remained missing:

\begin{snipenv}
\isakeywordONE{lemma}\isamarkupfalse%
\ AllI{\isacharcolon}{\kern0pt}\ \isakeywordTWO{assumes}\ {\isachardoublequoteopen}{\isasymAnd}x{\isachardot}{\kern0pt}\ P\ x{\isachardoublequoteclose}\ \isakeywordTWO{shows}\ {\isachardoublequoteopen}{\isasymforall}x{\isachardot}{\kern0pt}\ P\ x{\isachardoublequoteclose}\isanewline
\isadelimproof
\ \ %
\endisadelimproof
\isatagproof
\isakeywordONE{unfolding}\isamarkupfalse%
\ All{\isacharunderscore}{\kern0pt}def\isanewline
\isakeywordONE{proof}\isamarkupfalse%
\ {\isacharparenleft}{\kern0pt}rule\ ext{\isacharparenright}{\kern0pt}\isanewline
\ \ \isakeywordTHREE{fix}\isamarkupfalse%
\ x\isanewline
\ \ \isakeywordONE{from}\isamarkupfalse%
\ assms\ \isakeywordONE{have}\isamarkupfalse%
\ {\isachardoublequoteopen}P\ x{\isachardoublequoteclose}\ \isakeywordONE{{\isachardot}{\kern0pt}}\isamarkupfalse%
\isanewline
\ \ \isakeywordTHREE{thus}\isamarkupfalse%
\ {\isachardoublequoteopen}P\ x\ {\isacharequal}{\kern0pt}\ True{\isachardoublequoteclose}\isanewline
\ \ \ \ \isakeywordONE{by}\isamarkupfalse%
\ {\isacharparenleft}{\kern0pt}rule\ eqTrueI{\isacharparenright}{\kern0pt}\isanewline
\isakeywordONE{qed}\isamarkupfalse%
\endisatagproof
\end{snipenv}

\noindent From which finally we can derive the missing rules to use the existential quantifier
which were missing earlier:

\begin{snipenv}
\isakeywordONE{lemma}\isamarkupfalse%
\ exI{\isacharcolon}{\kern0pt}\ {\isachardoublequoteopen}P\ x\ {\isasymLongrightarrow}\ {\isasymexists}x{\isacharcolon}{\kern0pt}{\isacharcolon}{\kern0pt}{\isacharprime}{\kern0pt}a{\isachardot}{\kern0pt}\ P\ x{\isachardoublequoteclose}\isanewline
\isadelimproof
\ \ %
\endisadelimproof
\isatagproof
\isakeywordONE{unfolding}\isamarkupfalse%
\ Ex{\isacharunderscore}{\kern0pt}def\ \isakeywordONE{by}\isamarkupfalse%
\ {\isacharparenleft}{\kern0pt}iprover\ intro{\isacharcolon}{\kern0pt}\ AllI\ AllE\ impI\ mp{\isacharparenright}{\kern0pt}%
\endisatagproof
{\isafoldproof}%
\isadelimproof
\isanewline
\endisadelimproof
\isanewline
\isakeywordONE{lemma}\isamarkupfalse%
\ exE{\isacharcolon}{\kern0pt}\isanewline
\ \ \isakeywordTWO{assumes}\ major{\isacharcolon}{\kern0pt}\ {\isachardoublequoteopen}{\isasymexists}x{\isacharcolon}{\kern0pt}{\isacharcolon}{\kern0pt}{\isacharprime}{\kern0pt}a{\isachardot}{\kern0pt}\ P\ x{\isachardoublequoteclose}\isanewline
\ \ \ \ \isakeywordTWO{and}\ minor{\isacharcolon}{\kern0pt}\ {\isachardoublequoteopen}{\isasymAnd}x{\isachardot}{\kern0pt}\ P\ x\ {\isasymLongrightarrow}\ Q{\isachardoublequoteclose}\isanewline
\ \ \isakeywordTWO{shows}\ {\isachardoublequoteopen}Q{\isachardoublequoteclose}\isanewline
\isadelimproof
\endisadelimproof
\isatagproof
\isakeywordONE{proof}\isamarkupfalse%
\ {\isacharparenleft}{\kern0pt}rule\ major\ {\isacharbrackleft}{\kern0pt}unfolded\ Ex{\isacharunderscore}{\kern0pt}def{\isacharcomma}{\kern0pt}\ THEN\ spec{\isacharcomma}{\kern0pt}\ THEN\ mp{\isacharbrackright}{\kern0pt}{\isacharparenright}{\kern0pt}\isanewline
\ \ \isakeywordTHREE{show}\isamarkupfalse%
\ {\isachardoublequoteopen}{\isasymforall}x{\isachardot}{\kern0pt}\ P\ x\ {\isasymlongrightarrow}\ Q{\isachardoublequoteclose}\ \isanewline
\ \ \ \ \isakeywordONE{apply}\isamarkupfalse%
\ {\isacharparenleft}{\kern0pt}rule\ AllI{\isacharcomma}{\kern0pt}\ rule\ impI{\isacharparenright}{\kern0pt}\isanewline
\ \ \ \ \isakeywordONE{using}\isamarkupfalse%
\ minor\ \isakeywordONE{{\isachardot}{\kern0pt}}\isamarkupfalse%
\isanewline
\isakeywordONE{qed}\isamarkupfalse%
\endisatagproof
\end{snipenv}

\noindent As well as the rules for conjunction, which we had to skip earlier:

\begin{snipenv}
\isakeywordONE{lemma}\isamarkupfalse%
\ conjI{\isacharcolon}{\kern0pt}\ {\isachardoublequoteopen}{\isasymlbrakk}P{\isacharsemicolon}{\kern0pt}\ Q{\isasymrbrakk}\ {\isasymLongrightarrow}\ P\ {\isasymand}\ Q{\isachardoublequoteclose}\isanewline
\isadelimproof
\ \ %
\endisadelimproof
\isatagproof
\isakeywordONE{unfolding}\isamarkupfalse%
\ and{\isacharunderscore}{\kern0pt}def\ \isakeywordONE{by}\isamarkupfalse%
\ {\isacharparenleft}{\kern0pt}iprover\ intro{\isacharcolon}{\kern0pt}\ impI\ {\isacharbrackleft}{\kern0pt}THEN\ AllI{\isacharbrackright}{\kern0pt}\ mp{\isacharparenright}{\kern0pt}%
\endisatagproof
{\isafoldproof}%
\isadelimproof
\isanewline
\endisadelimproof
\isanewline
\isakeywordONE{lemma}\isamarkupfalse%
\ conjunct{\isadigit{1}}{\isacharcolon}{\kern0pt}\ {\isachardoublequoteopen}{\isasymlbrakk}P\ {\isasymand}\ Q{\isasymrbrakk}\ {\isasymLongrightarrow}\ P{\isachardoublequoteclose}\isanewline
\isadelimproof
\ \ %
\endisadelimproof
\isatagproof
\isakeywordONE{unfolding}\isamarkupfalse%
\ and{\isacharunderscore}{\kern0pt}def\ \isakeywordONE{by}\isamarkupfalse%
\ {\isacharparenleft}{\kern0pt}iprover\ intro{\isacharcolon}{\kern0pt}\ impI\ dest{\isacharcolon}{\kern0pt}\ spec\ mp{\isacharparenright}{\kern0pt}%
\endisatagproof
{\isafoldproof}%
\isadelimproof
\isanewline
\endisadelimproof
\isanewline
\isakeywordONE{lemma}\isamarkupfalse%
\ conjunct{\isadigit{2}}{\isacharcolon}{\kern0pt}\ {\isachardoublequoteopen}{\isasymlbrakk}P\ {\isasymand}\ Q{\isasymrbrakk}\ {\isasymLongrightarrow}\ Q{\isachardoublequoteclose}\isanewline
\isadelimproof
\ \ %
\endisadelimproof
\isatagproof
\isakeywordONE{unfolding}\isamarkupfalse%
\ and{\isacharunderscore}{\kern0pt}def\ \isakeywordONE{by}\isamarkupfalse%
\ {\isacharparenleft}{\kern0pt}iprover\ intro{\isacharcolon}{\kern0pt}\ impI\ dest{\isacharcolon}{\kern0pt}\ spec\ mp{\isacharparenright}{\kern0pt}%
\endisatagproof
{\isafoldproof}%
\end{snipenv}

\noindent (which we here again only sketch with the help of \texttt{iprover}, as there is nothing new interesting happening in the proofs)

\paragraph*{Definite description \& undefined} We include the definite description operator (written \texttt{THE}) for completeness, as it is used to define the \texttt{if-then-else} syntax.

\begin{snipenv}
\isakeywordONE{axiomatization}\isamarkupfalse%
\ The\ {\isacharcolon}{\kern0pt}{\isacharcolon}{\kern0pt}\ {\isachardoublequoteopen}{\isacharparenleft}{\kern0pt}{\isacharprime}{\kern0pt}a\ {\isasymRightarrow}\ bool{\isacharparenright}{\kern0pt}\ {\isasymRightarrow}\ {\isacharprime}{\kern0pt}a{\isachardoublequoteclose}\ {\isacharparenleft}{\kern0pt}\isakeywordTWO{binder}\ {\isacartoucheopen}THE\ {\isacartoucheclose}\ {\isadigit{1}}{\isadigit{0}}{\isacharparenright}{\kern0pt}\ \isakeywordTWO{where}\isanewline
\ the{\isacharunderscore}{\kern0pt}eq{\isacharunderscore}{\kern0pt}trivial{\isacharcolon}{\kern0pt}\ {\isachardoublequoteopen}{\isacharparenleft}{\kern0pt}THE\ x{\isachardot}{\kern0pt}\ x\ {\isacharequal}{\kern0pt}\ a{\isacharparenright}{\kern0pt}\ {\isacharequal}{\kern0pt}\ {\isacharparenleft}{\kern0pt}a{\isacharcolon}{\kern0pt}{\isacharcolon}{\kern0pt}{\isacharprime}{\kern0pt}a{\isacharparenright}{\kern0pt}{\isachardoublequoteclose}
\end{snipenv}

This operator is often difficult to accept for students who have not encountered
it before and who may be used to seeing logical terms constructively, as akin
to a programming language, for whom it naturally leads to the question ``what if the predicate given
as argument does not have a unique \texttt{x} which satisfies it?'' We answer
this in conjunction with the next axiomatised construct, namely the bare
\texttt{undefined}, and its deceivingly short axiom, that merely asserts that it
exists for any type \texttt{'a}:
\begin{snipenv}
\isakeywordONE{axiomatization}\isamarkupfalse%
\ undefined\ {\isacharcolon}{\kern0pt}{\isacharcolon}{\kern0pt}\ {\isacharprime}{\kern0pt}a
\end{snipenv}
Although not dissimilar from a mere definition like \texttt{THE\ x.\ True} in which
there is no unique value which \texttt{The} could select, both HOL and MiniHOL include this as its own axiom.
We found this useful:
it exposes even more directly than the description operators another source of frequent confusion in beginners: how are ill-defined values
prevented from causing harm?

\begin{snipenv}
\isakeywordONE{lemma}\isamarkupfalse%
\ the{\isacharunderscore}{\kern0pt}equality{\isacharcolon}{\kern0pt}\isanewline
\ \ \isakeywordTWO{assumes}\ {\isachardoublequoteopen}P\ a{\isachardoublequoteclose}\isanewline
\ \ \ \ \isakeywordTWO{and}\ {\isachardoublequoteopen}{\isasymAnd}x{\isachardot}{\kern0pt}\ P\ x\ {\isasymLongrightarrow}\ x\ {\isacharequal}{\kern0pt}\ a{\isachardoublequoteclose}\isanewline
\ \ \isakeywordTWO{shows}\ {\isachardoublequoteopen}{\isacharparenleft}{\kern0pt}THE\ x{\isachardot}{\kern0pt}\ P\ x{\isacharparenright}{\kern0pt}\ {\isacharequal}{\kern0pt}\ a{\isachardoublequoteclose}\isanewline
\isadelimproof
\endisadelimproof
\isatagproof
\isakeywordONE{proof}\isamarkupfalse%
\ {\isacharminus}{\kern0pt}\isanewline
\ \ \isakeywordONE{note}\isamarkupfalse%
\ the\ {\isacharequal}{\kern0pt}\ trans{\isacharbrackleft}{\kern0pt}OF\ arg{\isacharunderscore}{\kern0pt}cong\ {\isacharbrackleft}{\kern0pt}\isakeywordTWO{where}\ f{\isacharequal}{\kern0pt}The{\isacharbrackright}{\kern0pt}\ the{\isacharunderscore}{\kern0pt}eq{\isacharunderscore}{\kern0pt}trivial{\isacharcomma}{\kern0pt}\ of\ P\ a{\isacharbrackright}{\kern0pt}\isanewline
\ \ \isakeywordONE{have}\isamarkupfalse%
\ {\isachardoublequoteopen}P\ {\isacharequal}{\kern0pt}\ {\isacharparenleft}{\kern0pt}{\isasymlambda}x{\isachardot}{\kern0pt}\ x\ {\isacharequal}{\kern0pt}\ a{\isacharparenright}{\kern0pt}{\isachardoublequoteclose}\isanewline
\ \ \isakeywordONE{proof}\isamarkupfalse%
\ {\isacharparenleft}{\kern0pt}rule\ ext{\isacharcomma}{\kern0pt}\ rule\ iffI{\isacharparenright}{\kern0pt}\isanewline
\ \ \ \ \isakeywordTHREE{show}\isamarkupfalse%
\ {\isachardoublequoteopen}{\isasymAnd}x{\isachardot}{\kern0pt}\ P\ x\ {\isasymLongrightarrow}\ x\ {\isacharequal}{\kern0pt}\ a{\isachardoublequoteclose}\isanewline
\ \ \ \ \ \ \isakeywordONE{using}\isamarkupfalse%
\ assms{\isacharparenleft}{\kern0pt}{\isadigit{2}}{\isacharparenright}{\kern0pt}\ \isakeywordONE{{\isachardot}{\kern0pt}}\isamarkupfalse%
\isanewline
\ \ \isakeywordONE{next}\isamarkupfalse%
\isanewline
\ \ \ \ \isakeywordTHREE{fix}\isamarkupfalse%
\ x\isanewline
\ \ \ \ \isakeywordTHREE{assume}\isamarkupfalse%
\ {\isachardoublequoteopen}x\ {\isacharequal}{\kern0pt}\ a{\isachardoublequoteclose}\isanewline
\ \ \ \ \isakeywordTHREE{show}\isamarkupfalse%
\ {\isachardoublequoteopen}P\ x{\isachardoublequoteclose}\isanewline
\ \ \ \ \ \ \isakeywordONE{apply}\isamarkupfalse%
\ {\isacharparenleft}{\kern0pt}rule\ subst{\isacharbrackleft}{\kern0pt}OF\ sym{\isacharcomma}{\kern0pt}\ of\ x\ a\ {\isachardoublequoteopen}P{\isachardoublequoteclose}{\isacharbrackright}{\kern0pt}{\isacharparenright}{\kern0pt}\isanewline
\ \ \ \ \ \ \isakeywordONE{using}\isamarkupfalse%
\ {\isacartoucheopen}x\ {\isacharequal}{\kern0pt}\ a{\isacartoucheclose}\ {\isacartoucheopen}P\ a{\isacartoucheclose}\ \isakeywordONE{{\isachardot}{\kern0pt}}\isamarkupfalse%
\isanewline
\ \ \isakeywordONE{qed}\isamarkupfalse%
\isanewline
\ \ \isakeywordTHREE{show}\isamarkupfalse%
\ {\isacharquery}{\kern0pt}thesis\isanewline
\ \ \ \ \isakeywordONE{apply}\isamarkupfalse%
\ {\isacharparenleft}{\kern0pt}rule\ the{\isacharparenright}{\kern0pt}\isanewline
\ \ \ \ \isakeywordONE{using}\isamarkupfalse%
\ {\isacartoucheopen}P\ {\isacharequal}{\kern0pt}\ {\isacharparenleft}{\kern0pt}{\isasymlambda}x{\isachardot}{\kern0pt}\ x\ {\isacharequal}{\kern0pt}\ a{\isacharparenright}{\kern0pt}{\isacartoucheclose}\ \isakeywordONE{by}\isamarkupfalse%
\ assumption\isanewline
\isakeywordONE{qed}\isamarkupfalse%
\endisatagproof
{\isafoldproof}%
\isadelimproof
\isanewline
\endisadelimproof
\isanewline
\isakeywordONE{lemma}\isamarkupfalse%
\ theI{\isacharcolon}{\kern0pt}\isanewline
\ \ \isakeywordTWO{assumes}\ {\isachardoublequoteopen}P\ a{\isachardoublequoteclose}\isanewline
\ \ \ \ \isakeywordTWO{and}\ {\isachardoublequoteopen}{\isasymAnd}x{\isachardot}{\kern0pt}\ P\ x\ {\isasymLongrightarrow}\ x\ {\isacharequal}{\kern0pt}\ a{\isachardoublequoteclose}\isanewline
\ \ \isakeywordTWO{shows}\ {\isachardoublequoteopen}P\ {\isacharparenleft}{\kern0pt}THE\ x{\isachardot}{\kern0pt}\ P\ x{\isacharparenright}{\kern0pt}{\isachardoublequoteclose}\isanewline
\isadelimproof
\end{snipenv}

\noindent The informal intuitive answer is that, while such values
are perfectly acceptable terms of HOL, they will also cause any attempt to prove anything (no matter if innocuous triviality or outright falsity) to be ``stuck''. Slightly more formally, although we can
prove an introduction rule \texttt{theI}, there is no possible elimination rule
which we could prove to work with them.

(Of course, a fuller answer would have to argue about a semantics for the HOL we
have constructed. However, as we said at the beginning, % TODO: do so!
our course was about formalisation of mathematics and the practical use of a
proof assistant for doing so---providing a fuller answer was thus far outside the
already strained scope of our basic introduction.)

\paragraph*{Infinity} Ideally, MiniHOL would also introduce and discuss the axiom
of infinity, and how it is used to construct the type \texttt{Nat} of (Peano-style)
natural numbers in Isabelle/HOL.

In the present version, we omit this, for reasons of space: as the idea was to
present the whole theory in only a single 90 minute session, this put a hard
constraint on the amount of material that could be discussed in detail.

Instead, we only provided students with a very short informal description, both
of natural numbers and also of how the \textbf{datatype} package constructs
fixed points for newly declared data types to encode them in a similar fashion,
thus finally giving an idea of the answer to a question we mentioned in the beginning:
what is Isabelle doing when it is busy, often for a whole second or more, when it
encounters a new declaration of a data type?

Nevertheless, adding such a sub-theory to \texttt{MiniHOL} is desirable, and we
plan to include it in potential future iterations.

\paragraph*{Choice} Likewise and for similar reasons, we omit the Hilbert choice
operator (usually called \texttt{SOME} in Isabelle/HOL) from the basic theory,
as, thanks to the particular definition of the existential quantifier, it is not
actually necessary for any of the fundamental concepts.

However, it is not hard to add it, and we used a variant of MiniHOL without
excluded middle but with \texttt{Some} to demonstrate Diaconescu's proof~\cite{diaconescu}
that excluded middle is implied by the axiom of choice.

\section{Discussion}

%% \tsComm{
%%   context: semester-long course, but with project phase; together with the unavoidable
%%   facts of academic life (conference travel, illness, ...) resulted in 6 sessions
%%   to introduce Isabelle.
%% }

We used MiniHOL in a one-semester, 3 ECTS practical course on interactive theorem proving.
The course consisted of one 90 minute session per week (with optional homework exercises),
split into two phases: in the first half of the semester, we gave a
hands-on introduction to practical work with Isabelle/HOL, following (predominantly
the first half, but with some added examples taken from the second half) of the
\emph{Concrete Semantics} book and course by Nipkow et al.~\cite{concrete-semantics},
with only a few changes to move the introduction of the Isar proof language to
the beginning of the course, instead of following its initial period of only
apply-style proofs.

This familiarised our students with the ``normal'' use of Isabelle/HOL, introducing
data types (especially Peano-style natural numbers and lists), recursive functions
along proofs using induction, inductive predicates using \textbf{inductive}, and
proofs using the structured Isar language with various common proof patterns and
basic use of the proof methods \texttt{simp} and \texttt{auto}, as well as the use
of \texttt{sledgehammer}.

Our didactic aim was for students to become proficient in doing formalised mathematics. As such we neither mentioned nor encouraged any use
of LLM-based assistants or the idea of ``vibe coding'':
we do not believe this learning process can be externalised in this way. Nevertheless, it is possible that
at least some participants relied on such tools regardless in their homework and project submissions.
% TODO: how to argue for \"only a few" without making it convoluted?

At this point, we left the path of \emph{Concrete Semantics} which would continue
with using Isabelle to introduce its titular topic of programming language semantics,
and instead held a session on Isabelle/HOL's fundamentals using \texttt{MiniHOL}.

This has a double purpose: in ``peeling back'' the layers of automation course
participants had encountered so far, they were forced to write proofs manually, and as such build understanding
of how Isabelle's proofs function via the application of term rewriting in its
logical kernel. At the same time, in so doing, we collaboratively built up the fundamentals
of HOL: we started the session with a reduced version of \texttt{MiniHOL} fixing just the axioms
and a few desired theorems already known from Isabelle/HOL---mainly introduction and
elimination rules known from Isabelle/HOL---while the intermediate lemmas were
then built up over the session and continued in the optional homework exercises.

It might be argued that this hour spent on learning how to use \texttt{rule}
(and \texttt{erule}, \texttt{drule}, etc.) was unnecessary and should have
been spent on patterns more useful in practice. But we believe otherwise: not
only is it not the case that such rules are never used in practical Isabelle
theory developments\footnote{At a rough estimation, the Archive of Formal Proofs alone contains over
13000 uses of \texttt{erule}, and over 100000 uses of \texttt{rule}.}, but also,
having learned how to perform to single proof steps manually, students can gain
a better understanding of what is meant with the ``logical kernel'' of Isabelle
(as well as \emph{proof oracles}, i.e. proofs which are accepted without being
checked by the kernel).

Finally, in the second half of the course, students formed groups and
worked on a self-chosen formalisation project, with the weekly slot essentially
turning into optional Q \& A sessions for any problems they encountered during
their work.

%% \tsComm{Reforumlate the below}

\paragraph*{Constructive (Mini-)HOL?} Driven largely by the
increasing popularity of the Lean theorem prover~\cite{lean}, with which some of our students
had already had some experience, a recurring question in our course inevitably was: how
does Isabelle differ from a proof assistant based on dependent type theory instead
of simple types? And might it be
possible to implement a similar system inside of Isabelle (as either its own object
logic, or even as a sub-variant of HOL)?

Although not originally intended as such, MiniHOL also proved very useful
in this discussion: it is not at all hard to leave out e.g. the axiom of the
excluded middle from an object logic which comfortably fits into a single file,
and see what remains, and we encouraged our students to do such experiments.

In particular, it is possible to prove (following Diaconescu~\cite{diaconescu})
that the law of the excluded middle still holds even if it is not postulated as
an axiom, assuming Hilbert's (indefinite) description operator \texttt{Some} is
available, and doing so was set as a bonus exercise on the session's homework
sheet.

% how many did that?
%
% 9 attempted, 7 did good progress
% 4 succeded

\section{Conclusion}

%% \tsTodo{We're missing what happened after the MiniHOL session, should be mentioned somewhere}

MiniHOL has been used successfully in our course to familiarise students with both the basics of proof-writing and the fundamentals of the underlying logic of Isabelle/HOL.
Although it is not
easy to judge how well-received any particular part of a course is, both informal
feedback and the structured anonymous
course evaluation survey run independently by the university indicated
that students found it helpful, and we plan on continuing its use in future iterations of our course.
% TODO: what exactly?

%% \tsComm{Semantics via a locale?}

As was sketched out, there are also many possible extensions to MiniHOL, either to explore alternative
variations of higher-order logic, or to include further important concepts of Isabelle/HOL:
for example, we explained the construction of natural numbers only informally, and
the encoding of other data types\cite{datatypes}
not at all. While the course included a
short (informal) description of \emph{sorts} and their use for type class inference in the
remainder of the course, which focused on locales and type classes, this might
also be better presented in the context of MiniHOL.

\paragraph*{Acknowledgements}

The authors thank the TheDu '26 community for the helpful discussion,
and their students for their many questions about Isabelle and HOL.

\paragraph*{Funding}
This work was funded by the Deutsche Forschungsgemeinschaft (DFG,
German Research Foundation) – SFB 1608 – 501798263

%% \nocite{*}
\bibliographystyle{eptcs}
\bibliography{generic}

\begin{thebibliography}{10}
\providecommand{\bibitemdeclare}[2]{}
\providecommand{\surnamestart}{}
\providecommand{\surnameend}{}
\providecommand{\urlprefix}{Available at }
\providecommand{\url}[1]{\texttt{#1}}
\providecommand{\href}[2]{\texttt{#2}}
\providecommand{\urlalt}[2]{\href{#1}{#2}}
\providecommand{\doi}[1]{doi:\urlalt{https://doi.org/#1}{#1}}
\providecommand{\eprint}[1]{arXiv:\urlalt{https://arxiv.org/abs/#1}{#1}}
\providecommand{\bibinfo}[2]{#2}

\bibitemdeclare{book}{andrews}
\bibitem{andrews}
\bibinfo{author}{Peter~B \surnamestart Andrews\surnameend}
  (\bibinfo{year}{2002}): \emph{\bibinfo{title}{An Introduction to Mathematical
  Logic and Type Theory: To Truth Through Proof}}.
\newblock \bibinfo{publisher}{Springer}, \doi{10.1007/978-94-015-9934-4}.

\bibitemdeclare{inproceedings}{datatypes}
\bibitem{datatypes}
\bibinfo{author}{Stefan \surnamestart Berghofer\surnameend} \&
  \bibinfo{author}{Markus \surnamestart Wenzel\surnameend}
  (\bibinfo{year}{1999}): \emph{\bibinfo{title}{Inductive datatypes in
  HOL—lessons learned in Formal-Logic Engineering}}.
\newblock In: {\slshape \bibinfo{booktitle}{International Conference on Theorem
  Proving in Higher Order Logics}}, \bibinfo{organization}{Springer}, pp.
  \bibinfo{pages}{19--36}, \doi{10.1007/3-540-48256-3_3}.

\bibitemdeclare{article}{church}
\bibitem{church}
\bibinfo{author}{Alonzo \surnamestart Church\surnameend}
  (\bibinfo{year}{1940}): \emph{\bibinfo{title}{A Formulation of the Simple
  Theory of Types}}.
\newblock {\slshape \bibinfo{journal}{The journal of symbolic logic}}
  \bibinfo{volume}{5}(\bibinfo{number}{2}), pp. \bibinfo{pages}{56--68},
  \doi{10.2307/2266170}.

\bibitemdeclare{article}{diaconescu}
\bibitem{diaconescu}
\bibinfo{author}{Radu \surnamestart Diaconescu\surnameend}
  (\bibinfo{year}{1975}): \emph{\bibinfo{title}{Axiom of choice and
  complementation}}.
\newblock {\slshape \bibinfo{journal}{Proceedings of the American Mathematical
  Society}} \bibinfo{volume}{51}(\bibinfo{number}{1}), pp.
  \bibinfo{pages}{176--178}, \doi{10.1090/S0002-9939-1975-0373893-X}.

\bibitemdeclare{inbook}{gordon}
\bibitem{gordon}
\bibinfo{author}{Michael J.~C. \surnamestart Gordon\surnameend}
  (\bibinfo{year}{1988}): \emph{\bibinfo{title}{HOL: A Proof Generating System
  for Higher-Order Logic}}, pp. \bibinfo{pages}{73--128}.
\newblock \bibinfo{publisher}{Springer}, \doi{10.1007/978-1-4613-2007-4_3}.

\bibitemdeclare{inproceedings}{hollight}
\bibitem{hollight}
\bibinfo{author}{John \surnamestart Harrison\surnameend}
  (\bibinfo{year}{1996}): \emph{\bibinfo{title}{HOL Light: A tutorial
  introduction}}.
\newblock In: {\slshape \bibinfo{booktitle}{International Conference on Formal
  Methods in Computer-Aided Design}}, \bibinfo{organization}{Springer}, pp.
  \bibinfo{pages}{265--269}, \doi{10.1007/BFb0031814}.

\bibitemdeclare{article}{kuncar}
\bibitem{kuncar}
\bibinfo{author}{Ond{\v{r}}ej \surnamestart Kun{\v{c}}ar\surnameend} \&
  \bibinfo{author}{Andrei \surnamestart Popescu\surnameend}
  (\bibinfo{year}{2019}): \emph{\bibinfo{title}{A Consistent Foundation for
  Isabelle/HOL}}.
\newblock {\slshape \bibinfo{journal}{Journal of Automated Reasoning}}
  \bibinfo{volume}{62}(\bibinfo{number}{4}), pp. \bibinfo{pages}{531--555},
  \doi{10.1007/s10817-018-9454-8}.

\bibitemdeclare{inproceedings}{teaching-hol}
\bibitem{teaching-hol}
\bibinfo{author}{Simon~Tobias \surnamestart Lund\surnameend} \&
  \bibinfo{author}{J{\o}rgen \surnamestart Villadsen\surnameend}
  (\bibinfo{year}{2024}): \emph{\bibinfo{title}{Teaching higher-order logic
  using Isabelle}}.
\newblock In: {\slshape \bibinfo{booktitle}{Theorem Proving Components for
  Educational Software 2021 (ThEdu’21)}}, \doi{10.4204/EPTCS.400.5}.

\bibitemdeclare{inproceedings}{lean}
\bibitem{lean}
\bibinfo{author}{Leonardo~de \surnamestart Moura\surnameend} \&
  \bibinfo{author}{Sebastian \surnamestart Ullrich\surnameend}
  (\bibinfo{year}{2021}): \emph{\bibinfo{title}{The Lean 4 Theorem Prover and
  Programming Language}}.
\newblock In \bibinfo{editor}{Andr{\'e} \surnamestart Platzer\surnameend} \&
  \bibinfo{editor}{Geoff \surnamestart Sutcliffe\surnameend}, editors:
  {\slshape \bibinfo{booktitle}{Automated Deduction -- CADE 28}},
  \bibinfo{publisher}{Springer}, pp. \bibinfo{pages}{625--635},
  \doi{10.1007/978-3-030-79876-5_37}.

\bibitemdeclare{book}{fds}
\bibitem{fds}
\bibinfo{author}{Tobias \surnamestart Nipkow\surnameend}
  (\bibinfo{year}{2025}): \emph{\bibinfo{title}{Functional Data Structures and
  Algorithms: A Proof Assistant Approach}}.
\newblock \bibinfo{publisher}{ACM}, \doi{10.1145/3731369}.
\newblock \urlprefix\url{https://fdsa-book.net/}.

\bibitemdeclare{book}{concrete-semantics}
\bibitem{concrete-semantics}
\bibinfo{author}{Tobias \surnamestart Nipkow\surnameend} \&
  \bibinfo{author}{Gerwin \surnamestart Klein\surnameend}
  (\bibinfo{year}{2014}): \emph{\bibinfo{title}{Concrete semantics: with
  Isabelle/HOL}}.
\newblock \bibinfo{publisher}{Springer}, \doi{10.1007/978-3-319-10542-0}.
\newblock \urlprefix\url{http://concrete-semantics.org/}.

\bibitemdeclare{book}{isabelle}
\bibitem{isabelle}
\bibinfo{author}{Tobias \surnamestart Nipkow\surnameend},
  \bibinfo{author}{Markus \surnamestart Wenzel\surnameend} \&
  \bibinfo{author}{Lawrence~C \surnamestart Paulson\surnameend}
  (\bibinfo{year}{2002}): \emph{\bibinfo{title}{Isabelle/HOL: A Proof Assistant
  for Higher-Order Logic}}.
\newblock \bibinfo{publisher}{Springer}, \doi{10.1007/978-3-319-10542-0}.

\bibitemdeclare{misc}{isabelle-changeset}
\bibitem{isabelle-changeset}
\bibinfo{author}{Lawrence \surnamestart Paulson\surnameend}
  (\bibinfo{year}{2001}): \emph{\bibinfo{title}{Isabelle Changeset
  {\tt\footnotesize 8abfb4f7bd02}: partial restructuring to reduce dependence
  on Axiom of Choice}}.
\newblock
  \urlprefix\url{https://isabelle.cit.tum.de/repos/isabelle/rev/8abfb4f7bd02}.
\newblock \bibinfo{note}{This web interface is intermittedly unavailable.
  Alternatively, see the github mirror:
  \url{https://github.com/isabelle-prover/mirror-isabelle/commit/172ed4e41a473a17b8db4fa91281d413f71822fd},
  or consult the Isabelle website (\url{https://isabelle.in.tum.de}) on how to
  obtain a development checkout}.

\bibitemdeclare{inproceedings}{hol4}
\bibitem{hol4}
\bibinfo{author}{Konrad \surnamestart Slind\surnameend} \&
  \bibinfo{author}{Michael \surnamestart Norrish\surnameend}
  (\bibinfo{year}{2008}): \emph{\bibinfo{title}{A Brief Overview of HOL4}}.
\newblock In: {\slshape \bibinfo{booktitle}{International Conference on Theorem
  Proving in Higher Order Logics}}, \bibinfo{publisher}{Springer}, pp.
  \bibinfo{pages}{28--32}, \doi{10.1007/978-3-540-71067-7_6}.

\bibitemdeclare{inproceedings}{asta2}
\bibitem{asta2}
\bibinfo{author}{J{\o}rgen \surnamestart Villadsen\surnameend},
  \bibinfo{author}{Asta~Halkj{\ae}r \surnamestart From\surnameend} \&
  \bibinfo{author}{Patrick \surnamestart Blackburn\surnameend}
  (\bibinfo{year}{2022}): \emph{\bibinfo{title}{Teaching Intuitionistic and
  Classical Propositional Logic Using Isabelle}}.
\newblock In: {\slshape \bibinfo{booktitle}{Theorem Proving Components for
  Educational Software 2021 (ThEdu’21)}}, \doi{10.4204/EPTCS.354.6}.

\bibitemdeclare{article}{makarius}
\bibitem{makarius}
\bibinfo{author}{Makarius \surnamestart Wenzel\surnameend}
  (\bibinfo{year}{2007}): \emph{\bibinfo{title}{Isabelle/Isar—a generic
  framework for human-readable proof documents}}.
\newblock {\slshape \bibinfo{journal}{From Insight to Proof—Festschrift in
  Honour of Andrzej Trybulec}} \bibinfo{volume}{10}(\bibinfo{number}{23}), pp.
  \bibinfo{pages}{277--298}.
\newblock
  \urlprefix\url{https://wwwbroy.in.tum.de/~wenzelm/papers/isar-framework.pdf}.

\end{thebibliography}
\end{document}

% LocalWords:  MiniHOL